\newcount\Comments  
\documentclass[a4paper,UKenglish,cleveref, autoref, thm-restate]{lipics-v2021}

\pdfoutput=1
\hideLIPIcs

\usepackage{booktabs}
\usepackage{todonotes}
\usepackage{tikz}

\newcommand{\etodo}[3][]{%
    \ifnum\Comments=1
        {\todo[color=#2!25, size=\scriptsize, #1]{#3}}%
    \fi
}

\newcommand{\set}[1]{\left\{#1\right\}}
\newcommand{\maxmatch}[1]{m\left(#1\right)}
\newcommand{\leafpath}[1]{P\left(#1\right)}
\newcommand{\leaves}{U}
\newcommand{\pathends}{W}
\newcommand{\branches}{B}
\newcommand{\branchg}{S}

\title{Fast Computation and Its Limits in Graphical Reconfigurable Circuits: Decision, Leader Election, and Matching}

\titlerunning{Fast Computation and Its Limits in Graphical Reconfigurable Circuits}

\author{Matthias Artmann}{Paderborn University, Germany}{matthias.artmann@uni-paderborn.de}{https://orcid.org/0009-0006-4530-2303}{This author was supported by the DFG Project SCHE 1592/10-1.}{}

\author{Maria Kokkou}{Paderborn University, Germany}{maria.kokkou@uni-paderborn.de}{https://orcid.org/0009-0009-8892-3494}{This author was supported by the DFG Project SCHE 1592/10-1.}{}

\author{Othon Michail}{University of Patras, Greece}{othon.michail@upatras.gr}{https://orcid.org/0000-0002-6234-3960}{This author was supported by the funding program ``MEDICUS'' of the University of Patras.}{}

\author{Andreas Padalkin}{Paderborn University, Germany}{andreas.padalkin@uni-paderborn.de}{https://orcid.org/0000-0002-4601-9597}{}{}

\author{Will Rosenbaum}{University of Liverpool, UK}{w.rosenbaum@liverpool.ac.uk}{https://orcid.org/0000-0002-7723-9090}{}{}

\authorrunning{M. Artmann, M. Kokkou, O. Michail, A. Padalkin, W. Rosenbaum}

\ccsdesc[500]{Theory of computation~Distributed algorithms}

\keywords{Graphical reconfigurable circuits, regular languages, Presburger predicates, leader election, maximum matching, random graphs} 

\nolinenumbers 

\begin{document}

\maketitle

\begin{abstract}
In the graphical reconfigurable circuits (GRC) model, anonymous nodes of an arbitrary graph communicate via long-distance beeps on circuits that they can reconfigure locally in every round. We study what can be computed in this model and its variants fast, i.e., in constant, $\log\log n$, and $\log n$ rounds, and give upper and lower bounds on the round complexity of fundamental problems, together with characterizations of computability.

On oriented chains, we show that a language is decidable by deterministic algorithms in a constant number of rounds if and only if it is regular and that no other language is decidable in $o(\log n)$ rounds. For predicates on the cardinalities of the input symbols, we show that Presburger predicates need either a constant or a logarithmic number of rounds on oriented chains for deterministic algorithms, depending on whether they are monadically decomposable. We finally show that every Presburger predicate can be decided in $O(\log n)$ rounds with high probability on any connected graph.

For leader election by deterministic algorithms, we show that the impossibility result of Yamashita and Kameda carries over to GRC despite long-range communication, and that with unique identifiers a splicing argument gives an $\Omega(\log n)$ lower bound already on paths. For randomized algorithms, a simulation in the single-hop radio network model with strong collision detection shows that Las Vegas algorithms that do not use reconfiguration cannot succeed with high probability in $o(\log n)$ rounds. On complete graphs, we elect a unique leader with probability $1-o(1)$ in $O(\log\log n)$ rounds, faster than the $O(\log n)$ rounds of the previously best known algorithm, at the price of a weaker success probability and non-constant local space. We do so by a new technique of sampling Erd\H{o}s--R\'enyi random graphs over the edges used as private channels, which can be of independent interest.

Finally, we compute a maximum matching of a forest in $O(\log n)$ rounds with high probability, and deterministically given unique identifiers, by processing all leaf-to-branching-node paths in parallel so that the number of branching nodes halves in every iteration.

Our work shows how reconfiguration and long-range communication can give algorithms with sublogarithmic, and in some cases even constant, round complexity for problems whose complexity is much higher with traditional message-passing communication, while our lower bounds and impossibility results highlight the limits of this power.
\end{abstract}

\section{Introduction}
In distributed computing, the well-known beeping communication model of Cornejo and Kuhn~\cite{cornejo2010deploying} is based on the nodes exchanging limited information in the form of primitive signals called ``beeps''. In particular, a node either beeps or listens in each round and a listening node only learns whether at least one of its neighbors beeped. So a beep travels a single hop and the listener does not learn which neighbor sent it. Feldmann et al.~\cite{DBLP:journals/jcb/FeldmannPSD22} introduced the concept of reconfigurable circuits for the amoebot model of programmable matter~\cite{DerakhshandehDGRSS14}. In reconfigurable circuits, communication is still through beeps, but the beeps can travel longer distances through specific channels called \emph{circuits}. Intuitively, a circuit can be considered as a wire connecting multiple nodes. To construct a circuit, every edge has a constant number of pins and in every round, every node partitions the pins of its incident edges. The pins that are connected in these partitions form a circuit and a beep on a circuit reaches all nodes on it at once, however far apart they are. Since the nodes choose their partitions in every round, the circuits are \emph{reconfigurable}, that is, they can change during the execution. Emek, Gil and Harlev~\cite{DBLP:conf/wdag/EmekGH24} generalized the model from the triangular grid that was assumed in programmable matter to arbitrary graphs as the graphical reconfigurable circuits (GRC) model. 
In GRC, the nodes are anonymous and algorithms are boundedly uniform, that is, every node runs a state machine with finitely many states that depends only on its degree and its local input, and thus on global parameters such as the number of nodes only to the extent that its degree reveals them (e.g., on complete graphs, the degree reveals the number of nodes). Some of our results use variants of the model that go beyond bounded uniformity, in which the nodes have unique identifiers or know the graph.

Work on reconfigurable circuits has mostly focused on designing fast algorithms for specific problems, both in programmable matter and in GRC. We study fundamental problems at the scales of a constant, $\log\log n$ and $\log n$ rounds, give $\Omega(\log n)$ lower bounds and, for some problems, characterize what can be solved in a constant number of rounds or in $o(\log n)$ rounds.
Most of our lower bounds come from the finite memory of the nodes, the symmetry between anonymous nodes and the bounded amount of information that a round can carry across an edge or a cut.

A basic question about the computational power of a model with finite-state nodes is which properties of their inputs the nodes can decide and how fast. On an oriented chain whose nodes hold the letters of a word, deciding a property means deciding a language. If beeps only reach neighbors, even deciding whether a letter occurs an even number of times takes $\Omega(n)$ rounds, since after $r$ rounds, the state of a node only depends on the letters within distance $r$ of it. With circuits, we show that for deterministic algorithms, the languages that can be decided in a constant number of rounds are exactly the regular languages, as for the bus automata of Moshell and Rothstein~\cite{moshell1979bus}, and that no other language can be decided in $o(\log n)$ rounds. On other graphs, the nodes do not necessarily have an order, so the natural properties are predicates on the numbers of nodes with each letter, such as majority. Population protocols, where anonymous finite-state agents interact in pairs, compute exactly the predicates that can be expressed in Presburger arithmetic if every pair of agents can interact~\cite{DBLP:journals/dc/AngluinADFP06,DBLP:journals/dc/AngluinAER07}. Concretely, these are the predicates built with and, or and not from comparisons of weighted sums of these numbers with constants (as in majority) and from conditions on the remainders of such sums modulo constants (as in whether a letter occurs an even number of times). 
We show that every such predicate can be decided in $O(\log n)$ rounds with high probability on any connected graph and that on oriented chains, the number of rounds required by deterministic algorithms for such a predicate is either constant or logarithmic.
Our results for oriented chains are presented in \Cref{sec:languages-on-chains}.

Leader election is one of the most well-studied problems in distributed computing. In this problem, exactly one of the nodes needs to eventually enter a distinct leader state. Anonymous nodes have to break the symmetry between them, which is usually done by restricting the graphs, by giving the nodes unique identifiers or by randomization. 
We show that despite the long-range circuits, the characterization of Yamashita and Kameda~\cite{yamashita1996computing} for anonymous message passing carries over to GRC, namely that nodes that know the graph can elect a leader deterministically for every port numbering if and only if no port numbering makes two nodes indistinguishable. With unique identifiers of $O(\log n)$ bits, a splicing argument gives an $\Omega(\log n)$ lower bound for deterministic leader election, already on paths. With randomization, leader election with circuits was known to take $O(\log n)$ rounds with high probability~\cite{DBLP:journals/jcb/FeldmannPSD22,DBLP:journals/nc/PadalkinSW24,DBLP:conf/sand/WarnerS26a,DBLP:conf/wdag/EmekGH24}. On complete graphs, we show that Las Vegas algorithms that only communicate on a single fixed circuit that contains all nodes cannot finish within $o(\log n)$ rounds with high probability, by a simulation in single-hop radio networks with strong collision detection and a lower bound of Ghaffari, Lynch and Sastry~\cite{ghaffari2012leader}.
With reconfiguration, our Monte Carlo algorithm elects a unique leader on complete graphs with probability $1-o(1)$ within $O(\log\log n)$ rounds, an improvement over earlier $O(\log n)$ algorithms at the price of a weaker success probability and non-constant local space, by a novel approach of sampling an Erd\H{o}s--R\'enyi random graph over the edges used as private channels.
We present our leader election results in \Cref{sec:le}.

A matching is a set of edges such that no pair of edges shares a node and a maximum matching is a matching that contains the largest number of edges. Matching is one of the classic problems of graph theory and distributed computing. Whether a matching is maximal, that is, no edge can be added to it, can be checked locally, but whether it is maximum can depend on distant parts of the graph, since a matching can be enlarged along arbitrarily long paths between unmatched nodes. This makes maximum matching a natural problem for circuits, which can carry a beep across the whole graph in one round. On forests, a maximum matching can be found by repeatedly matching a leaf with its neighbor and removing both, but done step by step, this can take a linear number of steps. We show that with circuits, many of these steps can be carried out at the same time, which gives a maximum matching of a given forest in the graph within $O(\log n)$ rounds.
If symmetries are broken by randomization, the runtime holds with high probability.
If the nodes are given unique logarithmic-size IDs, the algorithm is deterministic.
The matching algorithm is presented in \Cref{sec:maximum-matching}.

\subsection{Related Work}\label{sec:related-work}
Communication over long distances through connections that the nodes choose locally is a concept that had been studied before the introduction of the reconfigurable circuits model. Moshell and Rothstein~\cite{moshell1979bus} study bus automata, which add a locally modifiable long-distance communication network to cellular automata. One-dimensional bus automata differ from circuits on a chain in the sense that their channels are directed. The languages that they accept in a constant number of clock intervals are exactly the regular languages, whereas two-dimensional bus automata also accept every language defined by a linear equation between the numbers of occurrences of the letters. Ben-Asher et al.~\cite{DBLP:journals/iandc/Ben-AsherLPS95} study a similar model on networks that do not need to be arrays, called reconfigurable networks, and characterize the problems that such networks of polynomial size solve in a constant number of rounds by classes such as L and NL. There, the network can be designed for the problem, whereas in GRC an algorithm has to work on the given graph.

Reconfigurable circuits bring this long-distance communication idea to programmable matter, where most of the tasks studied are geometric, such as compass alignment and shape recognition~\cite{DBLP:journals/jcb/FeldmannPSD22} and symmetry detection~\cite{DBLP:journals/nc/PadalkinSW24}, and the algorithms run in a special case of GRC that is restricted to subgraphs of an infinite triangular grid. GRC~\cite{DBLP:conf/wdag/EmekGH24} lifts this restriction to arbitrary graphs. Therein, many tasks that need $\tilde\Omega(\sqrt{n}+D)$ rounds in CONGEST are solved in a polylogarithmic number of rounds, where $D$ is the diameter. On the other hand, a large class of CONGEST lower bounds carries over to GRC, which gives, for example, $\Omega(n^2/(\log n\log\log n))$ rounds for deciding whether a graph is 3-colorable.

Some algorithms with circuits only rely on chains or trees instead of the geometry of the grid. Our algorithms build on some of them. On a chain with a leader at one end, the primary and secondary circuit (PASC) algorithm of Feldmann et al.~\cite{DBLP:journals/jcb/FeldmannPSD22} lets every node learn its distance to the leader in binary within $O(\log n)$ rounds, least significant bit first~\cite{DBLP:journals/nc/PadalkinSW24}. Padalkin and Scheideler~\cite{DBLP:journals/dc/PadalkinS26} use it to compute prefix sums and also give primitives on trees, such as choosing one node out of a given set in a constant number of rounds if the tree has a leader. Many of these algorithms need a leader, for example at one end of a chain for the PASC algorithm. Feldmann et al.~\cite{DBLP:journals/jcb/FeldmannPSD22} adapt a leader election algorithm of Gilbert and Newport~\cite{DBLP:conf/wdag/GilbertN15} for cliques in the beeping model to a global circuit, that is, a single circuit that contains all nodes, and elect a unique leader in $\Theta(\log n)$ rounds with high probability. Emek et al.~\cite{DBLP:conf/wdag/EmekGH24} use this algorithm in GRC as it is and Padalkin et al.~\cite{DBLP:journals/nc/PadalkinSW24} use a generalized version that elects a leader in each of several disjoint sets of nodes at once. With unique identifiers, a global circuit also allows deterministic leader election by letting the nodes beep their identifiers from the most significant bit, as in~\cite{DBLP:journals/nc/PadalkinSW24}, to find a largest identifier. Warner and Scheideler~\cite{DBLP:conf/sand/WarnerS26a} give an algorithm for lattices that always elects a unique leader in $O(\log n)$ rounds with high probability by merging trees whose roots toss coins.

Several of our results relate to work outside circuits. For leader election, we extend a characterization of Yamashita and Kameda~\cite{yamashita1996computing} for anonymous message passing, who show that if the nodes know the graph, deterministic leader election is possible for every port numbering if and only if the symmetricity of the graph is one. That is, under every port numbering, all nodes have different views, where the view of a node is the tree of all walks that start at it, labeled with the port numbers. Our lower bound on complete graphs transfers a lower bound of Ghaffari et al.~\cite{ghaffari2012leader} for Las Vegas leader election in single-hop radio networks with strong collision detection. Finally, our algorithm for maximum matchings on forests processes whole paths at once, namely all paths from a leaf to the nearest node of degree at least three. Miller and Reif~\cite{DBLP:journals/acr/MillerR89} observe that removing only the leaves of a tree in every step can take a linear number of steps and reduce every tree to a single node in a logarithmic number of steps by also compressing paths of nodes with a single child, as does the decomposition of Mertzios et al.~\cite{DBLP:journals/jcss/MertziosMSST25}, which contracts the paths whose inner nodes have degree two.

\section{Model and Preliminaries}\label{sec:model}

\subsection{The Model}

We work in the \emph{graphical reconfigurable circuits} (GRC) model of Emek, Gil and Harlev~\cite{DBLP:conf/wdag/EmekGH24}, which extends the reconfigurable circuits of the amoebot model~\cite{DBLP:journals/jcb/FeldmannPSD22} from the triangular grid to arbitrary graphs.
GRC is a model of distributed computation by anonymous nodes on an arbitrary graph, representing the network. Nodes communicate by beeping on \emph{circuits}, which provide long-range communication channels across the network. These circuits are formed by local connections established by the nodes and can be reconfigured in every round. 

For a graph $H$, we denote the degree of a vertex $u$ in $H$ by $d_H(u)$, simplified to $d(u)$ when clear from context, and the maximum degree of $H$ by $\Delta(H)=\max_{v\in V(H)}d_H(v)$. For $m\in\mathbb{N}_{>0}$ we write $[m]=\{1,\dots,m\}$ and define $\log=\log_2$. We reserve the term \emph{vertex} for the elements of auxiliary graphs such as view trees and random graphs and use \emph{node} throughout for the nodes of the network. 

Formally, the network is a connected, simple, undirected graph $G=(V,E)$ with $n=|V|$ \emph{nodes}. In the basic GRC model, nodes are anonymous and distinguish their incident edges only by a \emph{port labeling}, defined as a bijection from edges incident to $u$ to the integers $[d(u)]$. The collection $f_G=\{f_u\mid u\in V\}$ is a port labeling of the network (also called \emph{port numbering}), which we simplify to $f$ when clear from context. Unless stated otherwise, $f$ is chosen adversarially, so algorithms must be correct for every port numbering. Every edge $e$ carries $k$ \emph{pins} $(e,1),\dots,(e,k)$, where the constant $k$ is chosen by the algorithm designer. A pin is shared by the two endpoints of its edge, and each endpoint $u$ refers to it as $(f_u(e),i)$. Thus, the endpoints of $e$ may use different port labels for $e$, but they agree on the index $i$. Let $P_u$ be the set of pins of the edges incident to $u$. We state the number of pins used by each algorithm. Running times treat $k$ as a constant, with its dependence made explicit only in lower bounds.

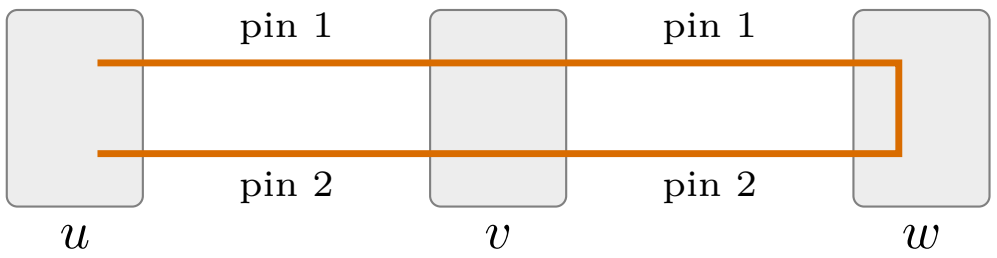
\begin{figure}[t]
    \centering
    \begin{tikzpicture}[
        box/.style={draw=black!50,fill=black!7,rounded corners=2pt},
        wire/.style={line width=1.3pt,orange!85!black},
        lab/.style={font=\scriptsize}]
        \foreach \x/\name in {0/u,2.8/v,5.6/w} {
            \draw[box] (\x-0.45,-0.65) rectangle (\x+0.45,0.65);
            \node[below] at (\x,-0.65) {$\name$};
        }
        \draw[wire] (0.15,0.3) -- (5.45,0.3) -- (5.45,-0.3) -- (0.15,-0.3);
        \node[lab,above] at (1.4,0.3) {pin $1$};
        \node[lab,below] at (1.4,-0.3) {pin $2$};
        \node[lab,above] at (4.2,0.3) {pin $1$};
        \node[lab,below] at (4.2,-0.3) {pin $2$};
    \end{tikzpicture}
    \caption{A circuit on a path with $k=2$ pins per edge. Node $u$ keeps its two pins in separate parts, $v$ joins pins of equal index, and $w$ places both its pins into one part. All four pins form one circuit, although $u$ cannot tell this from its own partition.}
    \label{fig:circuits}
\end{figure}

Computation proceeds in synchronous rounds $r=0,1,2,\dots$. At the beginning of round $r$, each node $u$ is in a state $S_u(r)$ that includes its \emph{local pin partition} $\mathcal{P}_u(r)$, a partition of $P_u$ into \emph{parts}. In round $0$, every pin forms its own part, that is, each part is a singleton. Two pins are \emph{linked} if some node places them in the same part. The \emph{circuits} of round $r$ are the equivalence classes of the reflexive and transitive closure of this relation (\Cref{fig:circuits}). A node knows its own partition but, in general, not which of its parts lie on the same circuit, since this depends on the partitions of possibly distant nodes.

In round $r$ every node $u$
\begin{enumerate}
    \item \emph{beeps} on a set of pins $B_u(r)\subseteq P_u$ chosen based on $S_u(r)$,
    \item obtains, for every pin $p\in P_u\setminus B_u(r)$, one bit that is $1$ if and only if some node beeps on a pin of the circuit containing $p$, and
    \item computes $S_u(r+1)$, including $\mathcal{P}_u(r+1)$, based on $S_u(r)$ and the bits obtained in step~2.
\end{enumerate}
In randomized algorithms, the choices in steps 1 and 3 may also depend on the private random bits of $u$.

A node therefore learns neither which nodes beep on a circuit nor how many of them do so, and it receives no feedback on any pin on which it beeps. We say that a node \emph{beeps on} a circuit if it beeps on at least one of its pins belonging to that circuit, and \emph{listens on} a circuit if it beeps on none of them.

In general, the partition used in round $r+1$ is determined by the nodes at the end of round $r$, for every $r\geq 0$. Therefore, a circuit that spans several nodes can first be used in round~$1$. A common such circuit is the \emph{global circuit}, a single circuit containing all nodes, formed when every node places all its pins into a single part. Our running times include this setup round. When algorithms are composed, we assume that the partition required for the first round of a subroutine is fixed in the last round of its predecessor, at no extra cost. 

If all parts are singletons, every pin is a private beeping channel between the two endpoints of its edge. For $k=1$ this resembles the beeping model of Cornejo and Kuhn~\cite{cornejo2010deploying}, except that nodes can address individual neighbors, which makes GRC stronger even without long circuits.

An algorithm assigns a state machine to every node. Following~\cite{DBLP:conf/wdag/EmekGH24}, algorithms are \emph{uniform}: the description of the state machine of any node $u$ is determined by the degree $d(u)$ and the local input of $u$ (if there is one) alone, independently of any global parameter of $G$ (other than what $d(u)$ reveals). An algorithm is \emph{boundedly uniform} if, in addition, its number of states is bounded independently of any global graph parameter, other than what $d(u)$ reveals. 
All our results are in the boundedly uniform model, except those in the variants with identifiers or topology knowledge (Section~\ref{subsec:variants}), which are outside it.\footnote{As in~\cite[Sec.~1.1 and~8, Thm.~5.1]{DBLP:conf/wdag/EmekGH24}, the state machine of a node may depend on its degree; for example, if the graphs are restricted to a family such as the complete graphs $K_n$, where the degree determines $n$, the machine may depend on $n$. We use this implied power of bounded uniformity only in Section~\ref{subsec:erdos-renyi}, where the graph is always $K_n$.} Nodes with equal degree and input start in the same state.  

In particular, if the degree is bounded, as on chains, every node is a finite automaton of constant size. On $K_n$, the degree $d(u)=n-1$ determines $n$, so the machine of a node may depend on $n$ through its degree; our main algorithm in Section~\ref{subsec:erdos-renyi} stores only $O(\log\log n)$ bits between rounds, i.e., at most doubly logarithmic in the degree. The \emph{running time} $T_A$ of an execution is the number of rounds until all nodes have produced their output, and for deterministic algorithms $T(n)$ is the maximum over all instances with $n$ nodes.

In randomized algorithms every node has independent private random bits. The instance, including the port numbering and identifiers (if any), is fixed in advance as before, and probabilities are over the random bits of the algorithm only. An event holds \emph{with high probability}  
if, for every constant $c>0$, it holds with probability at least $1-n^{-c}$. An algorithm runs in $O(f(n))$ rounds with high probability if for every $c>0$ there is a constant $C_c$ such that it terminates within $C_cf(n)$ rounds with probability at least $1-n^{-c}$. We write \emph{with probability $1-o(1)$} for a probability that tends to $1$ as $n\to\infty$. A \emph{Monte Carlo} algorithm may produce an incorrect output with some probability, whereas a \emph{Las Vegas} algorithm always produces a correct output and terminates with probability~$1$.

\subsection{Model Variants}\label{subsec:variants}

Beyond the basic GRC model, we use the following variants.
\begin{itemize}
    \item \emph{Topology-informed GRC}: Every node knows $G$ and has unbounded memory, but does not know the port numbering $f$ or which node of $G$ it is. Thus, the initial state of $u$ may additionally depend on $G$.
    \item \emph{GRC with unique IDs}: As part of its initial state, every node has a unique identifier, in binary, from an identifier space $\mathcal{U}$ of size $N\geq n$.
    \item \emph{Fixed-global-circuit GRC}: There is one pin per edge, and every node always keeps all its pins in one part, so all communication takes place on a single global circuit. 
\end{itemize}
Note that topology-informed GRC is not uniform, and GRC with unique IDs is not boundedly uniform.

We sometimes restrict the network graph to come from a specific graph family, for example chains $u_1,u_2,\ldots,u_n$ and complete graphs $K_n$. A \emph{chain} is a path $u_1,\dots,u_n$, either the whole network or a subgraph of it, in which case every node knows which of its incident edges belong to the chain.

In decision and function problems, every node additionally has an initial input from a finite set, e.g., a letter from a finite alphabet $\Sigma$.

\subsection{Problem Definitions}

\noindent\textbf{Chain orientation.} A chain $u_1,u_2,\dots,u_n$ is \emph{oriented} if every node knows which chain neighbor is its predecessor and which is its successor, consistently with the order of the chain: $u_{i+1}$ is the successor of $u_i$, so $u_1$ has no predecessor and $u_n$ has no successor. In the \emph{orientation problem}, the input is a chain without this information and the nodes must compute one of its two orientations.\\

\noindent\textbf{Deciding languages and predicates.} Let $\Sigma$ be a finite alphabet, and let every node $u$ have a letter $\lambda(u)\in\Sigma$ as local input. On an oriented chain $u_1,\dots,u_n$, these letters form the word $w=\lambda(u_1)\cdots\lambda(u_n)$. An algorithm \emph{decides} a language $L\subseteq\Sigma^*$ on oriented chains if every node outputs \emph{yes} if $w\in L$ and \emph{no} otherwise.\\

\noindent\textbf{Leader election.} Every node outputs \emph{leader} or \emph{non-leader}, and the output is correct if exactly one node outputs \emph{leader}. With identifiers, an additional requirement can be that every node also outputs the identifier of the leader. A deterministic algorithm \emph{solves leader election on $G$} if it is correct for every port numbering of $G$. A randomized algorithm for leader election is \emph{Las Vegas} if it never produces two leaders and, with probability $1$, every node eventually outputs the leader, and \emph{Monte Carlo} if it may fail with some probability.\\

\noindent\textbf{Local leader election.} Every edge must select one of its two endpoints as its \emph{local leader}, and both endpoints must agree on the selection.\\

\noindent\textbf{Maximum matching on forests.} The input is a forest $F=(V_F,E_F)$ that is a subgraph of the network, where every node knows which of its incident edges belong to $E_F$. A \emph{matching} is a set $M\subseteq E_F$ of edges no two of which share a node, and it is \emph{maximum} if no matching has more edges. Every node must output which of its incident edges belong to a common maximum matching $M$.

\subsection{Basic Processes}\label{subsec:basic}

\subsubsection{Communication Between Neighbors}

Suppose that all parts are singletons, so that every pin forms a circuit of its own and acts as a channel between the two endpoints of its edge. Thus, all pins can be used in parallel without interference. We define three primitives for communication between neighbors.\\
\noindent\emph{One-way signal:} If only one endpoint may beep, a single round and one pin suffice to transmit one bit; that endpoint beeps if and only if the bit is $1$, and the other endpoint hears a beep if and only if the bit is $1$.\\
\noindent\emph{OR of two bits:} If both endpoints hold a bit and beep on one pin if and only if their bit is $1$, then in one round a silent endpoint learns the OR of both bits, and a beeping endpoint knows that the OR is $1$.\\
\noindent\emph{Exchange of bits:} Suppose that the two endpoints of every edge each hold a bit for the other. With one pin per edge, two rounds suffice to exchange the bits: a node with bit $b$ beeps in the first round if $b=1$ and in the second round if $b=0$, and it learns the neighbor's bit in the round in which it is silent. With two pins per edge, the two rounds run in parallel, one on each pin, so a single round suffices. A message of $\ell$ bits is exchanged bit by bit, in $2\ell$ rounds with one pin and in $\ell$ rounds with two pins.

\subsubsection{Global Leader Election}

Feldmann et al.~\cite{DBLP:journals/jcb/FeldmannPSD22} give a randomized leader election algorithm for reconfigurable circuits in the amoebot model. Their algorithm needs no IDs and elects a leader in $\Theta(\log n)$ rounds with high probability, using coin-tossing tournaments among the candidates on a global circuit that is never reconfigured.\footnote{Under the assumption that all parts are singletons initially, the algorithm reconfigures the pins in the first round to establish a global circuit, which it then retains throughout the execution. This is merely a technicality imposed by the assumed initial configuration.} Emek et al.~\cite{DBLP:conf/wdag/EmekGH24} observe that the algorithm applies unchanged to GRC.

\begin{lemma}[\cite{DBLP:journals/jcb/FeldmannPSD22}]\label{lem:global-le}
    There is a randomized GRC algorithm with one pin per edge that, on every connected graph, elects a unique leader and lets all nodes terminate in $\Theta(\log n)$ rounds with high probability.
\end{lemma}

To the best of our knowledge, prior to our work, this was the best known running-time bound for leader election using long-range beeps. The algorithm is Monte Carlo: with failure probability at most $n^{-c}$, it may fail to elect a unique leader. We use this algorithm as a subroutine whenever needed, and also compare some of our leader election results against it.

\subsubsection{Chain Orientation}

To orient a chain, we first break the symmetry between the two endpoints of every edge. For this, every node iteratively tosses a coin and compares it with the coins of its neighbors. With two pins per edge, this takes one round, since a node beeps on pin~$1$ of each of its edges if it tossed heads and on pin~$2$ if it tossed tails. Notice that through the two pins the node also learns the result of its neighbor's coin toss. The first time two adjacent nodes toss different coins, the one that tossed heads becomes the local leader of the edge connecting them. At the end of every iteration, the nodes establish a global circuit and every node that has an edge without a local leader beeps. The nodes stop when no node beeps.

\begin{lemma}\label{lem:local-le}
    The local leader election terminates within $O(\log n)$ rounds with high probability and every edge has a local leader known to both endpoints.
    If nodes have unique IDs up to $N$, the algorithm is deterministic and terminates within $O(\log N)$ rounds.
\end{lemma}
\begin{proof}
    Let $c>0$ be a constant and let $X$ denote the event that after $\lceil(c+2)\log_2 n\rceil$ iterations, there exists a pair of adjacent nodes that have tossed the same sequence of coins.
    In every iteration, two adjacent nodes toss the same coin with probability $1/2$, independently of the other iterations, and there are at most $\binom{n}{2}$ pairs of adjacent nodes.
    We have
    \begin{equation}
        \Pr[X] \leq \binom{n}{2} \cdot \left(\frac{1}{2}\right)^{\lceil(c+2)\log_2 n\rceil} \leq n^2 \cdot n^{-(c+2)} = n^{-c}.
    \end{equation}
    For the first inequality, we apply the union bound.
    Hence, with high probability, such a pair does not exist, so every edge has a local leader and the local leader election terminates within $\lceil(c+2)\log_2 n\rceil$ iterations.
    When it terminates, no node has an edge without a local leader.
    Both endpoints of an edge learn both coins in every iteration, so they agree on the first iteration in which their coins differ and hence on the local leader.
    Each iteration consists of two rounds, so the local leader election terminates within $O(\log n)$ rounds.
    
    In case the nodes have unique IDs up to $N$, they exchange the binary representations of their IDs instead of random bits, starting from the least significant bit.
    This takes $O(\log N)$ rounds deterministically.
    Since $N$ is not known by the nodes, each iteration has an additional round where nodes beep if their ID has at least one more bit.
    If a neighbor of $u$ beeps while $u$ has no further bits, $u$ pads its ID with $0$s (tails).
    Once this round is silent, both nodes have transmitted their full ID.
\end{proof}

Observe that the local leader election procedure and the argumentation of \Cref{lem:local-le} hold for any graph. In the specific case of a chain, the pair of adjacent nodes is $n$ instead of $\binom{n}{2}$. 

\begin{figure}[t]
    \centering
    \begin{tikzpicture}[
      node box/.style={draw=black!50,fill=black!7,rounded corners=2pt},
      lab/.style={font=\scriptsize},
      circuit/.style={line width=1.4pt,orange!85!black,line join=round},
      other/.style={line width=1.4pt,blue!55,line join=round},
      beep/.style={circle,fill=orange!85!black,inner sep=2pt}]
      \foreach \i in {0,...,4} \draw[node box] (2.4*\i-0.5,-0.6) rectangle (2.4*\i+0.5,0.6);
      \draw[circuit] (0.5,-0.25) -- (1.9,-0.25) -- (2.9,0.25) -- (4.3,0.25) -- (5.3,0.25) -- (6.7,0.25) -- (7.7,-0.25) -- (9.1,-0.25);
      \draw[other] (0.5,0.25) -- (1.9,0.25) -- (2.9,-0.25) -- (4.3,-0.25) -- (5.3,-0.25) -- (6.7,-0.25) -- (7.7,0.25) -- (9.1,0.25);
      \foreach \x/\y in {0/-0.25, 2.4/0.25, 4.8/0.25, 7.2/-0.25}
        \draw[circuit,-latex] (\x+0.5,\y) -- (\x+0.95,\y);
      \node[beep] at (4.8,0.25) {};
      \foreach \x/\t/\b in {0/2/1, 2.4/1/2, 4.8/1/2, 7.2/2/1}{
        \node[lab] at (\x+0.36,0.45) {$\t$};
        \node[lab] at (\x+0.36,-0.45) {$\b$};}
      \foreach \x/\t/\b in {2.4/1/2, 4.8/2/1, 7.2/2/1, 9.6/1/2}{
        \node[lab] at (\x-0.36,0.45) {$\t$};
        \node[lab] at (\x-0.36,-0.45) {$\b$};}
    \end{tikzpicture}
    \caption{Orienting a chain with two pins per edge. The numbers are the names of the pins after the endpoint of every edge that is not its local leader has swapped them, so the two endpoints of an edge name its pins differently. Every node with two edges puts pin~$1$ of each edge into a part with pin~$2$ of the other edge, which forms two circuits. The global leader (dot) beeps on the orange circuit and every node takes the neighbor at its pin~$1$ on this circuit as its successor (arrows).}
    \label{fig:orientation}
  \end{figure}
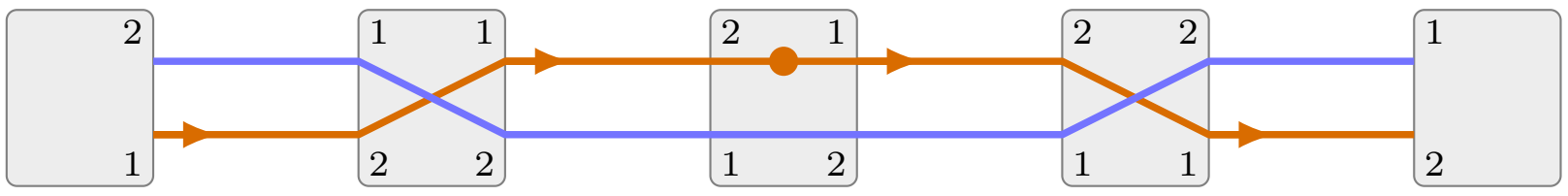

\begin{lemma}\label{lem:orientation}
    With two pins per edge, a chain can be oriented within $O(\log n)$ rounds with high probability, that is, every node learns which of its neighbors is its predecessor and which is its successor, such that $u$ is the successor of $v$ if and only if $v$ is the predecessor of $u$.
    If local leaders and a global leader are given, it takes $O(1)$ rounds deterministically.
\end{lemma}
\begin{proof}
    If $n=1$, there is nothing to do. Otherwise, the nodes first elect a local leader for every edge (\Cref{lem:local-le}) and then a global leader in $O(\log n)$ rounds with high probability 
    (\Cref{lem:global-le}).

    The idea is to build two circuits along the chain whose pins tell every node its successor. Initially, the two endpoints of every edge give its pins the same names. On every edge, the local leader keeps these names and the other endpoint swaps them, so the pin that one endpoint calls $1$ is called $2$ by the other. Every node with two edges puts pin~$1$ of each edge into a part with pin~$2$ of the other edge (\Cref{fig:orientation}). Since each of these parts contains one pin of each edge, the pins form two circuits along the chain, each with exactly one pin of every edge. If we follow a circuit out of a node through its pin~$1$, we enter the next node through its pin~$2$ and, unless it is an endpoint, leave it through its pin~$1$ again. So on each circuit, the pins called $1$ all point in the same direction.

    The global leader beeps on one of the two circuits. Every node takes the neighbor at its pin~$1$ on this circuit as its successor and the neighbor at its pin~$2$ as its predecessor, where an endpoint has only one of them. Since the pins called $1$ on this circuit all point in the same direction, this orients the chain. Apart from the local and global leader election, this takes a constant number of rounds.
\end{proof}

\section{Deciding Languages and Presburger Predicates}\label{sec:languages-on-chains}
In this section, except in \Cref{sec:beyond-chains}, the network is an oriented chain and the letters of its nodes form a word. A chain that is not oriented can be oriented within $O(\log n)$ rounds with high probability (\Cref{lem:orientation}), but the word depends on the orientation, so we assume that the orientation is part of the input. All our algorithms except the one of \Cref{claim:general} are deterministic and our lower bounds hold for deterministic algorithms. We first show that a language can be decided in a constant number of rounds if and only if it is regular and that no other language can be decided in $o(\log n)$ rounds. We then consider predicates on the numbers of nodes with each letter and show that a Presburger predicate can be decided in a constant number of rounds exactly when it is monadically decomposable and always within $O(\log n)$ rounds. Finally, we show lower bounds that hold for every $n$ and consider other graphs, on which every Presburger predicate can be decided within $O(\log n)$ rounds with high probability.

\begin{lemma}\label{claim:paths}
    On oriented chains, a language can be decided in a constant number of rounds if and only if it is regular.
\end{lemma}
\begin{proof}
    \emph{Regular $\Rightarrow$ constant rounds.} We adapt the construction of~\cite[Theorem~4.1a]{moshell1979bus}. Let $L$ be a regular language recognized by a DFA, $A$. Let $q_1,\ldots,q_m$ be the states of $A$, where $q_1$ is the initial state. We will use $m$ pins per edge where the $i$-th pin will correspond to the $i$-th state of $A$. For each transition $\delta(q_i,\sigma) = q_j$ of $A$, indicating that $A$ transitions from state $q_i$ to state $q_j$ with input letter $\sigma$, we connect pin $q_i$ of every node in the chain to pin $q_j$ if the label of the node in the chain is $\sigma$, where pin $q_i$ is on the edge to the predecessor of the node and pin $q_j$ is on the edge to its successor. The first node in the chain has no predecessor, so it does not connect any pins internally. Instead, if its label is $\sigma$, it beeps on the pin $q_j$ such that $\delta(q_1,\sigma) = q_j$. The last node in the chain has no successor, so it does not connect any pins internally. If it receives the beep on pin $q_i$ and its label is $\sigma$, it knows that the state of $A$ after reading the whole word is the state $q_j$ such that $\delta(q_i,\sigma) = q_j$. 
    In the following round, the nodes form a global circuit.
    If $q_j$ is an accepting state of $A$, the last node beeps on this circuit, otherwise it does not beep. Hence, every node knows whether the word is accepted in exactly three rounds, including the circuit setup round. If the chain has a single node, the node knows the whole word and decides alone.
    Observe that with one more pin per edge, two rounds suffice. Every node except the first and the last connects this pin of its two edges and the last node, with label $\sigma$, puts it into one part with every pin $q_i$ such that $\delta(q_i,\sigma)$ is accepting, without knowing on which pin the beep will arrive. Then the beep reaches the circuit of the new pins if and only if the word is accepted, so every node knows the answer after two rounds.

    Since circuits are undirected, a beep can also travel back to the left. However, following a pin to the right always ends at a single pin of the last edge and pins connected by a node end at the same one. So every circuit contains exactly one pin of the last edge and the last node receives the beep on exactly one pin, namely the state of $A$ after reading all letters except the last.

    \emph{Constant rounds $\Rightarrow$ regular.} Suppose that an algorithm with $k$ pins per edge decides $L$ on oriented chains in at most $T$ rounds, where $T$ is a constant. As in~\cite[Theorem~4.1b]{moshell1979bus}, we simulate the algorithm by a one-tape Turing machine (TM) in linear time. Then $L$ is regular, since a one-tape TM that runs in linear time only accepts regular languages by Hennie's theorem~\cite[Theorem~3]{hennie1965turing}.
    Let $v_1,\dots,v_n$ be the nodes from left to right and let $e_i$ be the edge between $v_i$ and $v_{i+1}$. The $i$-th cell initially contains the $i$-th letter of the input, which is the label of $v_i$. The TM replaces it by the initial state of $v_i$, which may depend on whether $v_i$ is an endpoint, and from then on the cell contains the current state of $v_i$. This needs finitely many tape symbols, since nodes are finite automata. In a round, the state of a node determines its local pin partition and the pins on which it beeps and its new state depends on its state and on which of its pins receive a beep. So in every round, the TM has to find out which pins lie in a circuit on which some node beeps.
    A circuit can extend to both sides of a node and cross the same edge several times, as in \Cref{fig:tm}(a). We say that two pins are connected through a set of nodes if they lie in the same circuit when all other nodes put each of their pins into a part of its own. A pin of an edge $e_i$ is connected to a beep from the left if it is connected through the nodes to the left of $e_i$ to a pin on which one of them beeps. The nodes to the left of $e_i$ share only the pins of $e_i$ with the nodes to its right. So for the nodes to the right of $e_i$, all that matters about the nodes to its left is which pins of $e_i$ are connected to each other through them and which are connected to a beep from the left. We call this the information for $e_i$ from the left. It consists of a partition of the $k$ pins of $e_i$ and $k$ bits, so it can be stored in a cell together with the state of a node or in the state of the TM. Being connected to a beep from the right and the information for $e_i$ from the right are defined in the same way (\Cref{fig:tm}(b) and (c)). The TM uses two passes over the tape per round.
    In the first pass, the TM goes from left to right and carries the information for the previous edge in its state. At the cell of $v_i$, it writes the information for $e_{i-1}$ from the left into the cell for the second pass and computes the information for $e_i$ from the left. The nodes to the left of $e_i$ are $v_i$ and the nodes to the left of $e_{i-1}$. So the TM merges two parts of $v_i$ whenever a pin of $e_{i-1}$ in one is connected to a pin of $e_{i-1}$ in the other through the nodes to the left of $e_{i-1}$. Two pins of $e_i$ are then connected through the nodes to the left of $e_i$ if and only if they lie in the same part after merging. A pin of $e_i$ is connected to a beep from the left if and only if its part after merging contains a pin on which $v_i$ beeps or a pin of $e_{i-1}$ that is connected to a beep from the left.
    In the second pass, the TM goes from right to left. At the cell of $v_i$, it carries the information for $e_i$ from the right in its state and the cell contains the information for $e_{i-1}$ from the left. The TM merges the parts of $v_i$ as in the first pass, using the information for $e_{i-1}$ from the left and for $e_i$ from the right. Two pins of $v_i$ then lie in the same circuit if and only if they lie in the same part after merging. A pin of $v_i$ receives a beep if and only if its part after merging contains a pin on which $v_i$ beeps, a pin of $e_{i-1}$ that is connected to a beep from the left or a pin of $e_i$ that is connected to a beep from the right. In \Cref{fig:tm}, for example, $v_8$ has four parts on the circuit, which are merged into a single part only by using the information from both sides. This part contains pin~5 of $e_7$, which is connected to a beep from the left, so all pins of $v_8$ on the circuit receive the beep. The TM then uses the current state of $v_i$ to compute the information for $e_{i-1}$ from the right and replaces this state by the new state of $v_i$.
    Each pass takes $O(n)$ steps, so all rounds take $O(Tn)=O(n)$ steps. During the second pass, the TM also checks whether all nodes have stopped, in which case it accepts if and only if they output that the word belongs to $L$.
    
    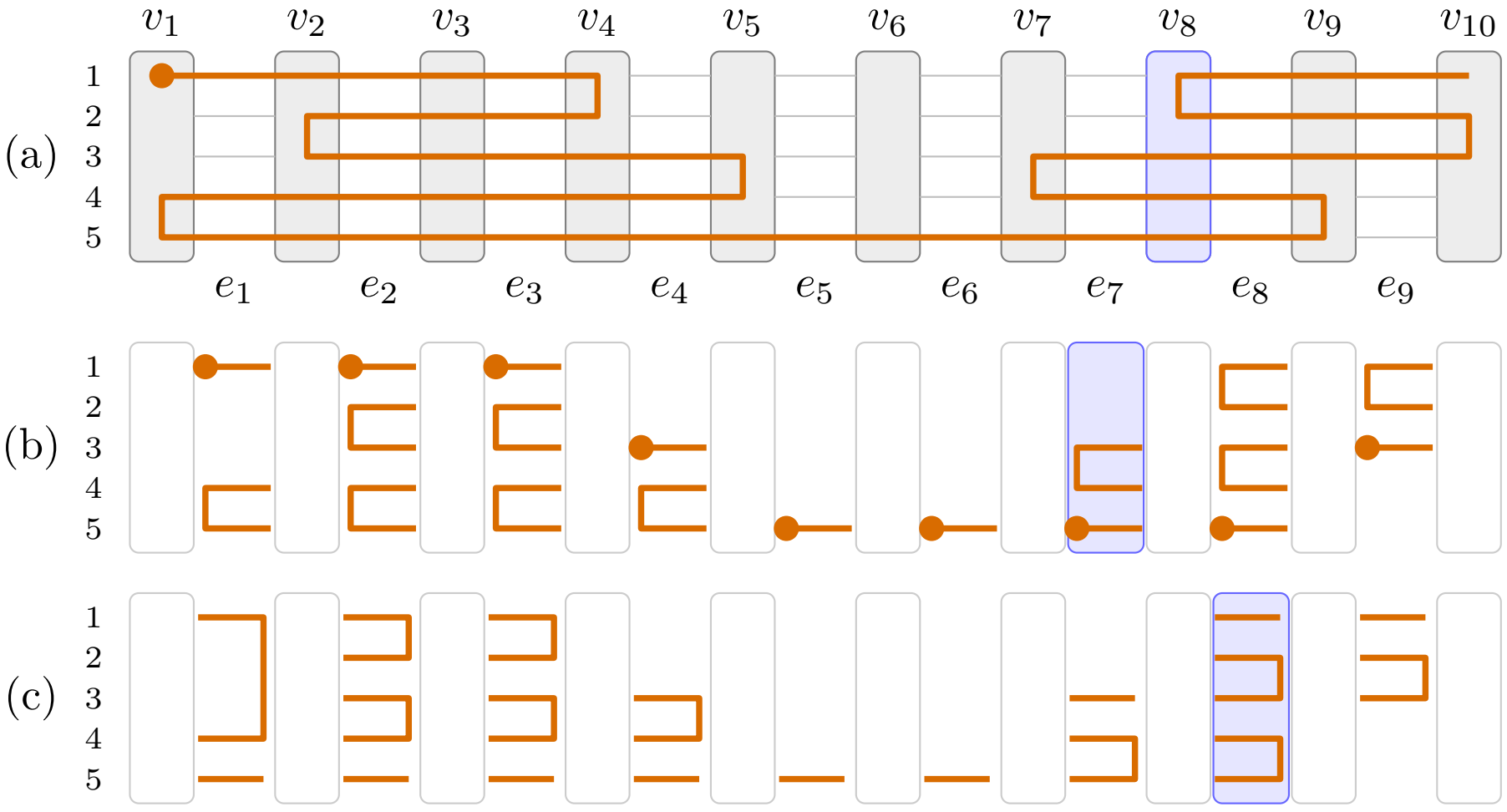
\begin{figure}[t]
        \centering
        \begin{tikzpicture}[xscale=1.15,yscale=0.32,
            node box/.style={draw=black!50,fill=black!7,rounded corners=2pt},
            pin/.style={black!25},
            circuit/.style={line width=1.4pt,orange!85!black,line join=round},
            beep/.style={circle,fill=orange!85!black,inner sep=2pt},
            ghost/.style={draw=black!20,rounded corners=2pt},
            used/.style={draw=blue!60,fill=blue!10,rounded corners=2pt}]
            \node at (0.1,-3) {(a)};
            \foreach \i in {1,...,10} {
              \draw[node box] (\i-0.22,-0.4) rectangle (\i+0.22,-5.6);
              \node[above] at (\i,-0.4) {$v_{\i}$};
            }
            \draw[node box,used] (7.78,-0.4) rectangle (8.22,-5.6);
            \foreach \i in {1,...,9} {
              \foreach \j in {1,...,5} \draw[pin] (\i+0.22,-\j) -- (\i+0.78,-\j);
              \node[below] at (\i+0.5,-5.6) {$e_{\i}$};
            }
            \foreach \j in {1,...,5} \node[left] at (0.7,-\j) {\scriptsize $\j$};
            \draw[circuit] (1,-1) -- (4,-1) -- (4,-2) -- (2,-2) -- (2,-3) -- (5,-3) -- (5,-4) -- (1,-4) -- (1,-5)
              -- (9,-5) -- (9,-4) -- (7,-4) -- (7,-3) -- (10,-3) -- (10,-2) -- (8,-2) -- (8,-1) -- (10,-1);
            \node[beep] at (1,-1) {};
            \begin{scope}[shift={(0,-7.2)}]
              \node at (0.1,-3) {(b)};
              \foreach \i in {1,...,10} \draw[ghost] (\i-0.22,-0.4) rectangle (\i+0.22,-5.6);
              \draw[used] (7.24,-0.4) rectangle (7.76,-5.6);
              \foreach \j in {1,...,5} \node[left] at (0.7,-\j) {\scriptsize $\j$};
              \draw[circuit] (1.3,-1) -- (1.75,-1) (1.75,-4) -- (1.3,-4) -- (1.3,-5) -- (1.75,-5); \node[beep] at (1.3,-1) {};
              \draw[circuit] (2.3,-1) -- (2.75,-1) (2.75,-2) -- (2.3,-2) -- (2.3,-3) -- (2.75,-3) (2.75,-4) -- (2.3,-4) -- (2.3,-5) -- (2.75,-5); \node[beep] at (2.3,-1) {};
              \draw[circuit] (3.3,-1) -- (3.75,-1) (3.75,-2) -- (3.3,-2) -- (3.3,-3) -- (3.75,-3) (3.75,-4) -- (3.3,-4) -- (3.3,-5) -- (3.75,-5); \node[beep] at (3.3,-1) {};
              \draw[circuit] (4.3,-3) -- (4.75,-3) (4.75,-4) -- (4.3,-4) -- (4.3,-5) -- (4.75,-5); \node[beep] at (4.3,-3) {};
              \draw[circuit] (5.3,-5) -- (5.75,-5); \node[beep] at (5.3,-5) {};
              \draw[circuit] (6.3,-5) -- (6.75,-5); \node[beep] at (6.3,-5) {};
              \draw[circuit] (7.3,-5) -- (7.75,-5) (7.75,-3) -- (7.3,-3) -- (7.3,-4) -- (7.75,-4); \node[beep] at (7.3,-5) {};
              \draw[circuit] (8.3,-5) -- (8.75,-5) (8.75,-3) -- (8.3,-3) -- (8.3,-4) -- (8.75,-4) (8.75,-1) -- (8.3,-1) -- (8.3,-2) -- (8.75,-2); \node[beep] at (8.3,-5) {};
              \draw[circuit] (9.3,-3) -- (9.75,-3) (9.75,-1) -- (9.3,-1) -- (9.3,-2) -- (9.75,-2); \node[beep] at (9.3,-3) {};
            \end{scope}
            \begin{scope}[shift={(0,-13.4)}]
              \node at (0.1,-3) {(c)};
              \foreach \i in {1,...,10} \draw[ghost] (\i-0.22,-0.4) rectangle (\i+0.22,-5.6);
              \draw[used] (8.24,-0.4) rectangle (8.76,-5.6);
              \foreach \j in {1,...,5} \node[left] at (0.7,-\j) {\scriptsize $\j$};
              \draw[circuit] (1.25,-1) -- (1.7,-1) -- (1.7,-4) -- (1.25,-4) (1.7,-5) -- (1.25,-5);
              \draw[circuit] (2.25,-1) -- (2.7,-1) -- (2.7,-2) -- (2.25,-2) (2.25,-3) -- (2.7,-3) -- (2.7,-4) -- (2.25,-4) (2.7,-5) -- (2.25,-5);
              \draw[circuit] (3.25,-1) -- (3.7,-1) -- (3.7,-2) -- (3.25,-2) (3.25,-3) -- (3.7,-3) -- (3.7,-4) -- (3.25,-4) (3.7,-5) -- (3.25,-5);
              \draw[circuit] (4.25,-3) -- (4.7,-3) -- (4.7,-4) -- (4.25,-4) (4.7,-5) -- (4.25,-5);
              \draw[circuit] (5.7,-5) -- (5.25,-5);
              \draw[circuit] (6.7,-5) -- (6.25,-5);
              \draw[circuit] (7.7,-3) -- (7.25,-3) (7.25,-4) -- (7.7,-4) -- (7.7,-5) -- (7.25,-5);
              \draw[circuit] (8.7,-1) -- (8.25,-1) (8.25,-2) -- (8.7,-2) -- (8.7,-3) -- (8.25,-3) (8.25,-4) -- (8.7,-4) -- (8.7,-5) -- (8.25,-5);
              \draw[circuit] (9.7,-1) -- (9.25,-1) (9.25,-2) -- (9.7,-2) -- (9.7,-3) -- (9.25,-3);
            \end{scope}
          \end{tikzpicture}
          \caption{(a) A circuit with $5$ pins per edge, on which $v_1$ beeps on pin~$1$. (b) The information for every edge from the left, which the TM computes in the first pass. (c) The information for every edge from the right, which the TM computes in the second pass. Since only $v_1$ beeps, no pin is connected to a beep from the right. Connected pins are joined and a dot marks a pin that is connected to the beep. In the second pass, the TM joins the highlighted connections to find which pins of $v_8$ lie in the same circuit. Here, all pins of $v_8$ on the circuit are joined and connected to the beep.}
        \label{fig:tm}
      \end{figure}
\end{proof}

Hartmanis~\cite[Theorem~2]{hartmanis1968complexity} strengthened Hennie's theorem by proving that if a one-tape TM runs in $o(n\log n)$ steps on every input of length $n$, it can only recognize regular languages.
This gives the following corollary.

\begin{corollary}\label{cor:gap}
    On oriented chains, every language that can be decided in $o(\log n)$ rounds is regular and can therefore be decided in three rounds. Equivalently, if a language is not regular, then every algorithm that decides it needs at least $c\log n$ rounds, for some $c>0$ and infinitely many $n$.
\end{corollary}
\begin{proof}
    In the proof of \Cref{claim:paths}, we have shown that one round on the chain can be simulated by a TM in $O(n)$ steps. Since the TM simulates rounds until all nodes have stopped, an algorithm that needs at most $T(n)$ rounds on inputs of length $n$ can be simulated by a TM in $O(nT(n))$ steps. If $T(n)=o(\log n)$, the TM needs $O(nT(n))=o(n\log n)$ steps, so the language is regular and by \Cref{claim:paths} it can be decided in three rounds, possibly by a different algorithm.
\end{proof}

For a word $w\in\Sigma^*$, let $p(w)=(x_\sigma(w))_{\sigma\in\Sigma}\in\mathbb{N}^\Sigma$ denote its \emph{Parikh vector}, where $x_\sigma(w)$ is the number of occurrences of $\sigma$ in $w$. A \emph{predicate on Parikh vectors} is a function $\varphi\colon\mathbb{N}^\Sigma\to\{\mathit{true},\mathit{false}\}$, and it defines the language $L_\varphi=\{w\in\Sigma^* \mid \varphi(p(w))\}$. A predicate on Parikh vectors is a \emph{Presburger predicate} if it is a Boolean combination of \emph{threshold predicates} $\sum_\sigma a_\sigma x_\sigma<c$ and \emph{remainder predicates} $\sum_\sigma a_\sigma x_\sigma\equiv c\pmod m$, where $a_\sigma,c\in\mathbb{Z}$ and $m\geq 1$. Following~\cite[Section~3]{ganardi2026constructing}, we call $\varphi$ \emph{monadically decomposable} if it is a Boolean combination of threshold and remainder predicates that each involve a single letter, that is, of predicates
$$
  x_\sigma<c \quad\text{and}\quad x_\sigma\equiv c\pmod m,
$$
where $\sigma\in\Sigma$, $c\in\mathbb{N}$ and $m\geq 1$. For example, $x_a\geq 2$ is monadically decomposable, and so is $x_a+x_b\equiv 0\pmod 2$, since it is equivalent to
$$
  \bigl(x_a\equiv 0 \!\!\pmod 2 \wedge x_b\equiv 0 \!\!\pmod 2\bigr)\vee\bigl(x_a\equiv 1 \!\!\pmod 2 \wedge x_b\equiv 1 \!\!\pmod 2\bigr).
$$

The following characterization is folklore. Let $\sigma_1,\dots,\sigma_s$ be the letters of $\Sigma$ in some fixed order, and call a word \emph{sorted} if it has the form $\sigma_1^{x_1}\cdots\sigma_s^{x_s}$, that is, $x_1$ copies of $\sigma_1$, followed by $x_2$ copies of $\sigma_2$, and so on. Ginsburg and Spanier~\cite[Lemma~1.2]{ginsburg1966bounded} showed that the set of sorted words in $L_\varphi$ is regular if and only if $\varphi$ is monadically decomposable. See~\cite[Section~3]{collins2025complexity} for this formulation.

\begin{lemma}\label{claim:separable}
    Let $\Sigma$ be a finite alphabet and let $\varphi$ be a predicate on Parikh vectors. Then $L_\varphi$ is regular if and only if $\varphi$ is monadically decomposable.
\end{lemma}
\begin{proof}
    If $\varphi$ is monadically decomposable, a DFA can check each condition $x_\sigma<c$ and $x_\sigma\equiv c\pmod m$ by counting, so $L_\varphi$ is regular. Conversely, if $L_\varphi$ is regular, then so is the set of its sorted words, $L_\varphi\cap\sigma_1^*\cdots\sigma_s^*$, so $\varphi$ is monadically decomposable by~\cite[Lemma~1.2]{ginsburg1966bounded}.
\end{proof}

By \Cref{claim:paths} and \Cref{claim:separable}, for a predicate $\varphi$ on Parikh vectors, $L_\varphi$ can be decided on oriented chains using circuits in a constant number of rounds if and only if $\varphi$ is monadically decomposable. For example, majority ($x_a>x_b$) is a Presburger predicate that is not monadically decomposable, since $\{w \mid x_a(w)>x_b(w)\}$ is not regular (e.g., by the pumping lemma).

\subsection{Presburger Predicates in $O(\log n)$ Rounds}
By \Cref{claim:separable} and \Cref{cor:gap}, if $\varphi$ is not monadically decomposable, every algorithm for $L_\varphi$ needs at least $c\log n$ rounds for infinitely many $n$. We now show that this is tight for Presburger predicates. 

\begin{lemma}\label{claim:presburger}
    For every Presburger predicate $\varphi$, the language $L_\varphi$ can be decided on oriented chains using circuits in $O(\log n)$ rounds, with a constant number of pins per edge.
\end{lemma}
\begin{proof}
   If the chain has a single node, it decides alone.  Otherwise, the last node learns the counts $x_\sigma$ and evaluates $\varphi$ on them. To compute $x_\sigma$ for a letter $\sigma$, we give weight $1$ to every node labeled $\sigma$ and weight $0$ to every other node, so that $x_\sigma$ is the prefix sum of the weights at the last node. Padalkin and Scheideler~\cite{DBLP:journals/dc/PadalkinS26} show that the PASC algorithm lets every node of an oriented chain with weights $0$ and $1$ learn its prefix sum bit by bit, least significant bit first, with two pins per edge and within $O(\log n)$ rounds.

    As nodes are finite automata, the last node cannot store the counts and it has to evaluate $\varphi$ on the bits as they arrive. For every Presburger predicate, there is a deterministic finite automaton that reads the binary representations of the counts in parallel, least significant bit first, and accepts exactly the encodings of the vectors that satisfy the predicate, with any number of leading zeros~\cite[Theorem~8.16]{demri2011verification} (see also \cite[Section~1.1 and Lemma~5]{boudet1996diophantine} where the automaton is deterministic). For majority, for example, the last node only has to remember whether $x_a$ or $x_b$ had bit $1$ in the last iteration in which their bits differed. The highest bit in which two numbers differ decides which number is larger and if their bits never differ, then $x_a=x_b$.

    The nodes run PASC for all letters in parallel, with separate pins for each letter, until PASC has stopped for every letter. A letter for which PASC stops earlier contributes zeros. In every iteration, the last node feeds the new bit of every count into the automaton for $\varphi$, so when PASC has stopped for all letters, it knows whether $\varphi$ holds. In one more round, it beeps the answer on a global circuit. This takes $O(\log n)$ rounds with a constant number of pins per edge. Every node only stores its state in PASC for every letter and, for the last node, the state of the automaton. So every node is a finite automaton.
\end{proof}

If a Presburger predicate $\varphi$ is monadically decomposable, $L_\varphi$ can be decided on oriented chains in a constant number of rounds (\Cref{claim:paths} and \Cref{claim:separable}). Otherwise, $L_\varphi$ is not regular (\Cref{claim:separable}), so it cannot be decided in $o(\log n)$ rounds (\Cref{cor:gap}), but it can be decided in $O(\log n)$ rounds (\Cref{claim:presburger}). Therefore, on oriented chains, the round complexity of a Presburger predicate is either constant or logarithmic depending on monadic decomposability.
The proof of \Cref{claim:presburger} works for every predicate that a finite automaton can evaluate in this way, such as ``$x_a$ is a power of two'', which is not a Presburger predicate.

\subsection{A Lower Bound for Every $n$}\label{sec:lower}
The lower bound we obtained from Hartmanis' theorem only holds for infinitely many $n$. We now show that counting the information that crosses a single edge of the chain gives lower bounds that hold for every $n$. Intuitively, only a bounded number of bits can cross an edge in each round, so if deciding a language requires many bits to cross an edge, it requires many rounds. We make this precise using communication complexity.

Let $L$ be a language and let $1\leq m<n$. In the \emph{two-party problem} for $L$, Alice knows a word $u$ of length $m$, Bob knows a word $v$ of length $n-m$ and they exchange bits until both know whether $uv\in L$.

The following claim is a deterministic version of~\cite[Theorem~7.1]{EmekGH24arxiv}
for a single edge. Emek et al.\ state it for randomized algorithms and reductions from set disjointness and note that it extends to other communication problems and to inputs on the nodes. We need the deterministic version, since deterministic and randomized communication complexity can differ. For example, deciding whether two numbers are equal requires only a constant number of bits with shared randomness.

\begin{lemma}\label{claim:bottleneck}
    If every deterministic protocol for the two-party problem for $L$ exchanges at least $D$ bits on some input, then every deterministic algorithm that decides $L$ on oriented chains using circuits with $k$ pins per edge needs at least
    $$
        \frac{D}{2k(\lceil\log_2 k\rceil+1)}
    $$
    rounds on some input of length $n$.
\end{lemma}
\begin{proof}
    Let $T$ be the largest number of rounds the algorithm needs on an input of length $n$. We turn the algorithm into a protocol, as in the proof of~\cite[Theorem~7.1]{EmekGH24arxiv}
    Alice simulates the first $m$ nodes, labeled with $u$, and Bob simulates the remaining $n-m$ nodes, labeled with $v$. By the proof of \Cref{claim:paths}, to simulate a round, Bob only needs the information from the left for the edge between their sides and Alice only needs the information from the right. Alice sends the information from the left by writing, for each pin of this edge, the smallest index of a pin that is connected to it through her nodes and whether it is connected to a beep from the left. This takes $k(\lceil\log_2 k\rceil+1)$ bits and Bob sends the information from the right in the same way, so simulating a round takes $2k(\lceil\log_2 k\rceil+1)$ bits. After $T$ rounds, all nodes know whether $uv\in L$. This gives a deterministic protocol for the two-party problem for $L$ that exchanges at most $2Tk(\lceil\log_2 k\rceil+1)$ bits on every input. By assumption, this protocol exchanges at least $D$ bits on some input. Hence $T\geq D/(2k(\lceil\log_2 k\rceil+1))$, that is, the algorithm needs at least this many rounds on some input of length $n$.
\end{proof}

The argument does not use that the nodes are finite automata or that they do not know $n$. For a predicate $\varphi$ on Parikh vectors, \Cref{claim:bottleneck} gives $\Omega(\log n)$ rounds for every $n$ whenever the two-party problem for $L_\varphi$ with $m=\lfloor n/2\rfloor$ needs $\Omega(\log n)$ bits. For example, this is the case for majority. If Alice's word consists of $\alpha$ $a$'s and Bob's word of $\beta$ $b$'s, both filled up with a third letter $c$, where $\alpha,\beta\leq\lfloor n/2\rfloor$, then majority holds if and only if $\alpha>\beta$ and deciding this requires $\log_2(\lfloor n/2\rfloor+1)$ bits by the fooling-set argument. Together with \Cref{claim:presburger}, majority therefore needs $\Theta(\log n)$ rounds for every $n$ on oriented chains with a constant number of pins per edge.

\subsection{Beyond Chains}\label{sec:beyond-chains}
So far, we have considered oriented chains on which the input is a word written along the chain. On other graphs, the nodes do not necessarily have an order, so the input is a letter at every node and deciding a predicate $\varphi$ on Parikh vectors means that every node outputs whether $\varphi$ holds for the numbers of nodes with each letter. Consider graphs in which a node can tell from its degree that it is a universal vertex (i.e., adjacent to all other nodes) such as stars, wheels and complete graphs. Such a node learns the letters of all its neighbors in one round, with one pin per letter on every edge. Since its transition function may depend on its degree, it can map these letters directly to whether $\varphi$ holds and tell all other nodes through its edges in the next round. This works for every predicate on Parikh vectors. Adding auxiliary edges of unbounded degree to a chain can therefore make the problem trivial, for example if we add all edges of the complete graph.

The lower bound of \Cref{claim:bottleneck} does not depend on the graph being a chain. Its proof works for any set of $s$ edges that splits a graph into two sides, as in~\cite[Theorem~7.1]{EmekGH24arxiv}. Alice and Bob each simulate one side and in each round they exchange at most $sk(\lceil\log_2(sk)\rceil+1)$ bits in each direction. Since $\varphi$ only depends on the Parikh vector, Alice and Bob can read the labels of their sides as words, so this is the two-party problem for $L_\varphi$, where $m$ is the number of nodes in Alice's side. For majority, if Bob's side has at least $m$ nodes, this gives at least $\log_2(m+1)/(2sk(\lceil\log_2(sk)\rceil+1))$ rounds, as in the example after \Cref{claim:bottleneck}. For instance, take two stars with $m$ nodes each whose centers are joined by an edge. Each center can learn the Parikh vector of its own star in a constant number of rounds, but majority still needs $\Omega(\log m)$ rounds, since everything one star learns about the other has to cross the single edge between the centers. More generally, if majority can be decided in a constant number of rounds with a constant number of pins per edge, then every set of $m\leq n/2$ nodes is joined to the remaining nodes by $s$ edges with $s(\log_2 s+1)=\Omega(\log m)$. Chains and trees of bounded degree do not have this property, so majority cannot be decided in a constant number of rounds on them. However, on other graphs, such as grids, this argument does not rule it out.

The algorithm of \Cref{claim:presburger} extends to every connected graph by first computing a spanning tree. Unlike the other algorithms in this section, the resulting algorithm is randomized.

\begin{lemma}\label{claim:general}
    For every Presburger predicate $\varphi$, there is a randomized algorithm that on every connected graph and with a constant number of pins per edge decides $\varphi$ within $O(\log n)$ rounds with high probability.
\end{lemma}
\begin{proof}
    If $n=1$, the node decides alone. Otherwise, the nodes first elect a global leader in $O(\log n)$ rounds with high probability using for example the algorithm of \Cref{lem:global-le}. They then compute a spanning tree in the same way as the leader election algorithm of Warner and Scheideler~\cite{DBLP:conf/sand/WarnerS26a}, which builds one as an intermediate step. Initially, every node is the root of a single-node tree. In every phase, the root of every tree tosses a coin for its tree. Every tree that tossed tails and is adjacent to a tree that tossed heads merges into it. To let the nodes learn the coin of their tree, the nodes of every tree put one pin of each of their tree edges into the same part, which gives every tree its own circuit, and every root that tossed heads beeps on the circuit of its tree. In the next round, every pin forms its own circuit and every node of a tree that tossed heads beeps on all its edges, so every node of a tree that tossed tails learns whether it has a neighbor in a tree that tossed heads. For the merged trees to remain trees, a tree that tossed tails attaches through a single edge. With its root as the leader, the tree elects one of its nodes that have a neighbor in a tree that tossed heads, which takes a constant number of rounds~\cite{DBLP:journals/dc/PadalkinS26}. The elected node adds the edge to one such neighbor to the tree and informs the neighbor by beeping on this edge. The root of the tree that tossed tails is no longer a root. Every phase takes a constant number of rounds and after $O(\log n)$ phases, a single tree remains with high probability~\cite{DBLP:conf/sand/WarnerS26a}, by the same argument as in the analysis of the compass alignment algorithm of Feldmann et al.~\cite{DBLP:journals/jcb/FeldmannPSD22}, with trees as regions and the root of a tree as its only candidate. To detect when a single tree remains, the global leader beeps on the circuit of its tree after every phase and in the next round, every node that did not receive this beep beeps on a global circuit. If no node beeps, the tree of the global leader spans the graph.

    We replace every tree edge by two directed edges, one in each direction. The resulting directed graph has an Euler tour that starts and ends at the leader and every node can follow it locally.
    A node entered through a tree edge leaves through its next tree edge in the cyclic order of its port numbers. The $2n-1$ positions of the tour form an oriented chain in which a node with $d$ tree edges occurs $d$ times or $d+1$ times if it is the leader. Every tree edge corresponds to two edges of the chain, one for each direction, and it gets separate pins for each of them. Both endpoints of a tree edge know which of them added it to the tree, so they agree on which pins belong to which direction. Every occurrence owns the pins of the direction through which the tour enters it and of the direction through which it leaves. The tour first leaves the leader through its tree edge with the smallest port number and ends when it enters the leader through its tree edge with the largest port number, so the first occurrence of the leader has no predecessor and its last occurrence has no successor. Every node plays the role of each of its occurrences and connects and beeps on these pins as that occurrence would on the chain. Since every pin of the chain is a different pin of the graph, the circuits are the same and every occurrence receives what it would receive on the chain. Every node counts its letter only once, at the occurrence where the tour leaves it through its tree edge with the smallest port number and all other occurrences get a new letter. The nodes then decide $\varphi$ applied to the counts of the original letters, which is again a Presburger predicate. On this chain, the algorithm of~\Cref{claim:presburger} takes $O(\log n)$ rounds and since a node of degree $d$ occurs at most $d+1$ times, its state machine is still finite.
\end{proof}

\section{Leader Election}\label{sec:le}

In this section, we study leader election in the GRC model. We first show that reconfiguration does not remove the impossibility of deterministic leader election in anonymous networks, by extending the characterization of Yamashita and Kameda~\cite{yamashita1996computing}. We then show that, even with identifiers, deterministic algorithms require a logarithmic number of rounds. Next, by a simulation in the single-hop radio network model with strong collision detection of Ghaffari, Lynch, and Sastry~\cite{ghaffari2012leader}, we show that without reconfiguration, randomized Las Vegas algorithms cannot terminate in sublogarithmic time with high probability. Finally, we show that on complete graphs, reconfiguration and randomization together allow leader election in sublogarithmic time, at the cost of a small error probability and non-constant local space. Our algorithms sample Erd\H{o}s--R\'enyi random graphs using the edges as private channels, a technique that may be of independent interest.

\subsection{Deterministic Leader Election in Anonymous GRC}

The following definitions are largely adopted from \cite{yamashita1996computing}. Let $G=(V,E)$ be a connected, undirected graph with at least two nodes, representing the communication network. Let $f_u$ denote a \emph{port labeling} at a node $u$, that is, a bijection from edges incident to $u$ to the integers $\{1,2,\ldots,d(u)\}$, where $d(u)$ is the degree of $u$ in $G$. Let $f_G=\{f_u\mid u\in V\}$ denote a port labeling of the network (also called \emph{port numbering} to distinguish it from the individual port labelings of nodes), which we simplify to $f$ when clear from context. 

For each node $u\in V$, the \emph{view} $T_f(u)$ of $u$ is the infinite, labeled, rooted tree obtained by unfolding $G$ from $u$ (also called the \emph{view tree} of $u$). Its root corresponds to $u$. Its vertices represent occurrences of network nodes along all possible finite walks in $G$ starting at $u$, and its edges are labeled at their endpoints by the corresponding port numbers; that is, each tree edge corresponding to an edge $e=\{v,w\}\in E$ is labeled at its endpoints by $f_v(e)$ and $f_w(e)$, respectively. Throughout this subsection, we use \emph{node} to refer to a node of $G$ and \emph{tree vertex} to refer to a vertex of a view tree.\footnote{We note that Yamashita and Kameda \cite{yamashita1996computing} use the reverse naming convention.}

We say that two views are \emph{similar} (or \emph{equivalent}), denoted by $T_f(u)\equiv T_f(v)$, if there exists a root- and label-preserving graph isomorphism between them.

We use the following result from \cite{yamashita1996computing}.

\begin{lemma}[\cite{yamashita1996computing}]\label{lem:yamashita}
Let $u,v\in V$ be distinct nodes such that $T_f(u)\equiv T_f(v)$. Consider any two tree vertices $x$ and $y$ in $T_f(u)$ and $T_f(v)$, respectively, that correspond under an isomorphism between the two view trees. Let $w,z\in V$ be the network nodes represented by $x$ and $y$, respectively. Then
\[
T_f(w)\equiv T_f(z)
\qquad\text{and}\qquad
w\neq z.
\]
\end{lemma}

As a corollary of the preceding lemma (Corollary~1 of~\cite{yamashita1996computing}), all equivalence classes induced by view similarity have the same cardinality. 

For a port numbering $f$ of a graph $G$ with $n$ nodes, define
\[
s_f=\frac{n}{|\mathcal{T}_f|},
\]
where $\mathcal{T}_f$ denotes the set of distinct views under $f$. Thus, $s_f$ is the common cardinality of the equivalence classes induced by view similarity.

The \emph{symmetricity} of $G$ is defined as
\[
\sigma(G)=\max_{f} s_f,
\]
where the maximum is taken over all valid port numberings $f$ of $G$.

Yamashita and Kameda~\cite{yamashita1996computing} establish that deterministic leader election is solvable in the topology-informed model, in which nodes know the network topology, if and only if $\sigma(G)=1$. Their indistinguishability argument shows that, when starting in identical states, nodes with equivalent views cannot be distinguished by a deterministic algorithm. In a synchronous execution, this follows by induction on rounds: corresponding neighbors send identical messages, so nodes with equivalent views receive identical information and remain in identical states throughout the execution.

We first show that the indistinguishability argument of~\cite{yamashita1996computing} extends to the basic GRC model of Section~\ref{sec:model} (boundedly uniform, no IDs, nodes know nothing about $G$ beyond their degree), despite its long-range circuits and their reconfiguration. We then consider the topology-informed variant of GRC, in which every node knows $G$, and obtain an exact characterization of the graphs on which deterministic leader election is solvable (Theorem~\ref{thm:grc-characterization}).

\begin{lemma}\label{lem:identical-states}
Let $f$ be a port numbering of a connected graph $G$. For every deterministic GRC algorithm and every round $r\geq 0$, nodes with equivalent views under $f$ have identical local states at the beginning of round $r$.
\end{lemma}

\begin{proof}
Since $f$ does not change during the execution, neither do the views. We proceed by induction on $r$. For $r=0$, nodes with equivalent views have equal degrees (the degree equals the number of children of the root). Since initial states are determined by the degree, these nodes have identical initial states, including their singleton local pin partitions.

Assume the claim for round $r$, let $u,v\in V(G)$ be distinct nodes such that $T_f(u)\equiv T_f(v)$, and fix an isomorphism $\varphi$ between the two view trees. By Lemma~\ref{lem:yamashita} and the induction hypothesis, corresponding tree vertices in the two view trees represent nodes with equivalent views and identical local states, and thus with identical label-relative beeping sets and local pin partitions. In particular, in round $r$, $u$ and $v$ beep on corresponding pins (i.e., pins with the same port label and index).

Consider a pin $(e,i)$ of $u$ on which $u$ does not beep. Some node beeps on the circuit of $(e,i)$ if and only if there exist a finite sequence of pins $(e,i)=(e_0,i_0),(e_1,i_1),\ldots,(e_\ell,i_\ell)$ and nodes $w_1,\ldots,w_\ell,w_{\ell+1}$ such that, for every $1\leq j\leq\ell$, node $w_j$ is incident to both $e_{j-1}$ and $e_j$ and the pins $(e_{j-1},i_{j-1})$ and $(e_j,i_j)$ belong to the same part of its local pin partition. In other words, each $w_j$ joins two consecutive pins in the chain. Moreover, $w_{\ell+1}$ is an endpoint of $e_\ell$ that beeps on pin $(e_\ell,i_\ell)$, so the chain terminates at a pin on which some node beeps. Setting $w_0=u$, any two consecutive nodes $w_j,w_{j+1}$ are endpoints of $e_j$, so they are either equal (two consecutive joins at the same node) or adjacent via $e_j$ (the chain crosses $e_j$). Thus, the sequence $w_0,\ldots,w_{\ell+1}$ corresponds to a walk $x_0,\ldots,x_{\ell+1}$ in $T_f(u)$ starting at the root, with $x_j$ representing $w_j$ for each $j$. Whenever $w_{j+1}=w_j$, the walk stays at the current tree vertex; otherwise, it moves along the child edge whose port label at $w_j$ is $f_{w_j}(e_j)$.
 
Given this walk in $T_f(u)$, let $z_j$ be the node represented by $\varphi(x_j)$ in $T_f(v)$, for each $0\leq j\leq \ell+1$. In particular, $z_0=v$. By Lemma~\ref{lem:yamashita} and the induction hypothesis, $S_{z_j}(r)=S_{w_j}(r)$ for every $0\leq j\leq\ell+1$, and since $z_j$ and $w_j$ have equivalent views, $d(z_j)=d(w_j)$. For $0\leq j\leq\ell$, let $e'_j$ be the edge incident to $z_j$ with $f_{z_j}(e'_j)=f_{w_j}(e_j)$. If $w_{j+1}=w_j$, then $z_{j+1}=z_j$; otherwise, since $\varphi$ preserves edge labels, $e'_j$ connects $z_j$ and $z_{j+1}$ with $f_{z_{j+1}}(e'_j)=f_{w_{j+1}}(e_j)$. Hence, for each $1\leq j\leq\ell$, node $z_j$ has $(e'_{j-1},i_{j-1})$ and $(e'_j,i_j)$ in the same part of its local pin partition, and $z_{\ell+1}$ beeps on $(e'_\ell,i_\ell)$. Therefore, some node beeps on the circuit of the pin $(e'_0,i)$ of $v$, whose port label is $f_u(e)$, and on which $v$ does not beep.

Consequently, if $u$ obtains $1$ on $(e,i)$ in round $r$, then $v$ obtains $1$ on the corresponding pin; by symmetry, the converse also holds. Hence $u$ and $v$ obtain identical bits on corresponding pins in round $r$, and since step (iii) is deterministic, $S_u(r+1)=S_v(r+1)$.
\end{proof}

\begin{theorem}\label{thm:grc-impossibility}
Let $G$ be a connected graph with $\sigma(G)>1$. Then no deterministic GRC algorithm solves leader election on $G$ for every port numbering.
\end{theorem}
\begin{proof}
Let $f$ be a port numbering with $s_f=\sigma(G)>1$. Since all view equivalence classes under $f$ have cardinality $s_f\geq 2$, Lemma~\ref{lem:identical-states} implies that in every round $r$, every class consists of at least two nodes $u,v$ with $S_u(r)=S_v(r)$. Thus, in every round, either all nodes of a class declare themselves leader or none does, so no unique leader is elected.
\end{proof}

\begin{remark}
The impossibility extends to GRC algorithms that may additionally permute their port labels at the end of each round, as a deterministic function of their local state. Such a relabeling can be simulated without physical relabeling: each node $u$ stores its current permutation $\pi_u$ and
interprets its pins and port labels through $\pi_u$. This yields a deterministic GRC algorithm whose local executions are identical to those of the original one.
\end{remark}

We now consider the \emph{topology-informed GRC}, that is, the extension of the GRC model in which every node knows $G$ (but neither $f$ nor which node of $G$ it is) and has unbounded local memory, and in which the initial state of a node $u$ may depend on $G$ and $d(u)$. 

For $p\geq 0$, we denote by $T^p_f(u)$ the \emph{truncated view} of depth $p$, obtained from $T_f(u)$ by removing all tree vertices at distance more than $p$ from the root.

\begin{theorem}\label{thm:grc-characterization}
Let $G$ be a connected graph. Deterministic leader election is solvable in topology-informed GRC on $G$ for every port numbering if and only if $\sigma(G)=1$.
\end{theorem}

\begin{proof}
If $\sigma(G)>1$, the proof of Theorem~\ref{thm:grc-impossibility} applies: knowledge of $G$ and unbounded memory are common to all nodes, so nodes with equivalent views still start in identical states, and Lemma~\ref{lem:identical-states} holds.

Conversely, let $\sigma(G)=1$, and let $A_{EL}$ be the leader election algorithm of Yamashita and Kameda~\cite[Lemma~6]{yamashita1996computing} for the topology-informed model. $A_{EL}$ is pseudo-synchronous: it proceeds in phases $p+1=1,\ldots,2(n-1)$, in each of which every node $u$ sends its truncated view $T^p_f(u)$ through every port and waits for a message from every port. Afterwards, each node decides locally from $T^{2(n-1)}_f(u)$. In a synchronous execution, phase $p+1$ coincides with round $p+1$. We simulate each such round $t=p+1$ by a phase of $2L_t$ GRC rounds, where $L_t$ is defined below. Throughout, every node places each pin $(e,1)$ in its own part, so the circuit of $(e,1)$ consists of that pin alone and acts as a beeping channel between the two endpoints of $e$.

Since $G$ is known, every node can compute, for each $t$, an integer $L_t$ and an injective encoding of all truncated views of depth $t-1$ that can arise in $G$ under any port numbering, as bit strings of length exactly $L_t$. In phase $t$, for each port $q$, node $u$ encodes the message that $A_{EL}$ sends through $q$ in round $t$ as a string $b_1\cdots b_{L_t}$. For $s=1,\ldots,L_t$, in round $(2s-1)$ of the phase, $u$ beeps on the pin of port $q$ if and only if $b_s=1$, and in round $2s$ if and only if $b_s=0$. Let $b'_s$ be the bit sent by the other endpoint. If $b_s=0$, then $u$ is silent in round $2s-1$ and hears a beep there if and only if $b'_s=1$; if $b_s=1$, then $u$ is silent in round $2s$ and hears a beep there if and only if $b'_s=0$. Thus, at the end of the phase, $u$ knows the string received through each port, decodes the round-$t$ messages of $A_{EL}$, and performs the local computation of round $t$ of $A_{EL}$.

By induction on $t$, at the end of phase $t$ the state of every node contains its state after round $t$ of $A_{EL}$. The base case holds because initial states in both models are determined by $G$ and $d(u)$, and port labels in GRC are the port numbers of the message-passing model. Thus, after phase $2(n-1)$, every node makes the same decision as in $A_{EL}$, so a unique leader is elected.
\end{proof}

By Theorem~\ref{thm:grc-impossibility}, deterministic leader election in the standard (uniform, bounded-memory) GRC model, where nodes know neither $G$ nor $n$, requires $\sigma(G)=1$. An exact characterization of the graph classes that admit it remains open.

\subsection{Deterministic Lower Bounds for Leader Election on a Path}

In this section, we prove the following result that gives a logarithmic lower bound for deterministic leader election in (even-lengthed) paths.

\begin{theorem}\label{the:deterministic-LE}
    Deterministic leader election on paths with $n = 2m$ nodes and IDs of size $O(\log n)$ bits requires $\Omega(\frac{1}{k} \log n)$ rounds in the GRC model.
\end{theorem}

In order to prove Theorem~\ref{the:deterministic-LE}, we consider the execution of an algorithm $A$ on inputs in which vertices may contain ports and associated pins that do not connect to other nodes. More formally, a \emph{graph with half-edges} is a pair $G = (V, E)$ where the edge set $E$ may contain multiple singletons of the form $\set{u}$ for each vertex $u \in V$. Each singleton $\set{u} \in E$ is a \emph{half-edge} incident to $u$ and has an associated port label $j \in [\deg(u)]$ together with associated pins at the port. Here, $\deg(u)$ counts the number of edges and half-edges incident to $u$. 

In an execution of an algorithm $A$ on a graph with half-edges, a vertex $u$ does not distinguish between half-edges incident to $u$ and ordinary edges. Thus, $u$ can rewire the pins associated with incident half-edges, and beeps will be transmitted to these pins as in the standard GRC model, except that these beeps will not cross an edge to another vertex. In particular, any algorithm $A$ for the standard GRC model can be executed on a graph with half-edges (though a correct algorithm for the standard model need not produce ``correct'' output if the graph contains half-edges). 

Let $G$ be a graph with half-edges and $A$ an algorithm. For a half-edge $\set{u}$ with pins $(u,1), (u,2), \ldots, (u, k)$, the \emph{transcript} of $\set{u}$ for an execution of $A$ on $G$ consists of the sequence of states of the pins (beeping or quiet) throughout the execution. Thus, if the execution lasts for $T$ rounds, the transcript consists of $k T$ bits. We say that two half-edges $\set{u}$ and $\set{v}$ are \emph{indistinguishable} if they have the same transcript. 

The following lemma shows that if a graph $G = (V, E)$ contains half-edges $\set{u}$ and $\set{v}$ that are indistinguishable during an execution of an algorithm $A$, then the entire execution of the algorithm will be the same on the graph $G'$ formed by replacing the two half-edges $\set{u}$ and $\set{v}$ with the edge $\set{u, v}$. More generally, we say that the edge $\set{u, v}$ replacing half-edges $\set{u}$ and $\set{v}$ is a \emph{glued edge} and $G'$ is the \emph{$u,v$-glued graph}.

\begin{lemma}\label{lem:indistinguishable}
    Let $G = (V, E)$ be a (possibly disconnected) graph with $n$ vertices and distinct half-edges $\set{u}$ and $\set{v}$. Consider an execution of an algorithm $A$ on $G$, and suppose $\set{u}$ and $\set{v}$ are indistinguishable for the first $T$ rounds of the execution. Let $G'$ be the $u, v$-glued graph of $G$, and consider an execution of $A$ on $G'$. Then for every $t \leq T$ and every $w \in V$, $w$ is in the same state at the end of round $t$ in $G$ as it is in $G'$. Thus, the executions of $A$ on $G$ and $G'$ are indistinguishable to all vertices.
\end{lemma}
\begin{proof}
    We argue by induction on $T$. The base case $T = 0$ is trivial because the initial state of every vertex $w$ in $G$ and $G'$ is the same. For the inductive step, suppose the conclusion holds up to time $T-1$. Thus at the end of round $T-1$, every vertex $w$ is in the same state in $G$ and $G'$. Therefore, in round $T$, each vertex chooses the same local pin partition and performs the same beeps in $G$ and $G'$. Since $\set{u}$ and $\set{v}$ are indistinguishable at time $T$, the transcript of beeps along these half-edges in $G$ are identical to each other in round $T$. In particular, for each pair of pins $(\set{u}, i)$ and $(\set{v}, i)$, $(\set{u}, i)$'s equivalence class in the circuit partition of $G$ beeps if and only if $(\set{v}, i)$'s equivalence class beeps as well. In the glued graph $G'$, for $e = \set{u, v}$, the equivalence class of $(e, i)$ is the union of the equivalence classes of $(\set{u}, i)$ and $(\set{v}, i)$. By the definition of the execution, this equivalence class will beep if and only if either one of the equivalence classes of $(\set{u}, i)$ or $(\set{v}, i)$ beeps, which is equivalent to both of these equivalence classes beeping by the indistinguishability of  $\set{u}$ and $\set{v}$ in $G$. Thus, for every pin $(e', j)$ in the network, $e'$ hears a beep in $G$ in round $T$ if and only if it hears a beep in $G'$ in round $T$, hence each vertex $w$ is in the same state in $G'$ as it is in $G$ at the end of round $T$.
\end{proof}

\begin{proof}[Proof of Theorem~\ref{the:deterministic-LE}]
    Let $n = 2m$, and consider the family $H_1, H_2, \ldots, H_n$ of graphs with half-edges where $H_i$ consists of a path $(u_{i,1}, u_{i,2}, \ldots, u_{i, m})$ where $u_{i, m}$ is incident to a half-edge, $\set{u_{i, m}}$ and this is the only half-edge in $H_i$. Here, the vertex IDs in all of the $H_i$ are pair-wise disjoint, so there are $mn = O(n^2)$ distinct IDs in total. Suppose $A$ is a deterministic algorithm for leader election that for any path of length $n$ elects a leader in at most $T$ rounds. For each $i, j$ with $1 \leq i < j \leq n$, let $G_{i, j} = H_i \cup H_j$, and let $G'_{i, j}$ be the graph (without half-edges) formed by gluing $\set{u_{i, m}}$ and $\set{u_{j, m}}$. Thus, $G'_{i,j}$ is a path of length $n = 2m$.

    For each $H_i$, let $t_i$ denote the $kT$-bit transcript of beeps at the half-edge $\set{u_i}$ in the first $T$ rounds of an execution of $A$ on $H_i$. Since there are $n$ graphs $H_i$ and at most $2^{kT}$ such transcripts, there is a set $I \subset [n]$ of indices with $|I| \geq n / 2^{kT}$ such that for all $i \in I$, the $\set{u_{i, m}}$ are pair-wise indistinguishable. Observe that if $i, j \in I$, then $G'_{i, j}$ is a path of length $n$ without half-edges, thus $A$ should correctly perform leader election on each $G'_{i, j}$ in at most $T$ rounds. By Lemma~\ref{lem:indistinguishable}, since $A$ halts on $G'_{i, j}$ in at most $T$ rounds, it also halts on $G_{i, j}$ in at most $T$ rounds, and each vertex produces the same output in $G_{i, j}$ and $G'_{i, j}$. 

    Finally, towards a contradiction, suppose $|I| \geq 3$, and without loss of generality, assume $1, 2, 3 \in I$. Suppose without loss of generality that when $A$ is executed on $G'_{1, 2}$, $A$ elects a leader in $H_1$, hence the leader is not in $H_2$. By indistinguishability, $A$ must also elect a leader in $H_1$ when run on $G'_{1, 3}$, hence it does not elect a leader in $H_3$. Applying indistiguishability again, this implies that when $A$ is run on $G'_{2, 3}$, it elects neither a leader in $H_2$ nor in $H_3$, hence it does not elect any leader, a contradiction. Therefore, we must have $|I| \leq 2$, hence $n / 2^{kT} \leq 2$, implying that $T \geq \frac{1}{k} \log n - 1$, as desired.
\end{proof}

\begin{remark}
    In the proof of Theorem~\ref{the:deterministic-LE}, the size of the graph, $n$, only plays a role in controlling the size of the vertex IDs, where we assume that the universe of possible vertex IDs is $N = O(n^2)$ (i.e., IDs are $2 \log n$ bits). More generally, the proof shows that for any $N = \Omega(n^2)$, then $\Omega(\frac 1 k \log N)$ rounds are necessary for deterministic leader election with IDs taken from the range $[N]$. 
\end{remark}

\subsection{Lower Bound for Randomized Leader Election without Reconfiguration}

We consider the GRC model on the complete graph $K_n$ with $n=2\eta$ nodes, restricted to a single fixed global circuit containing all nodes, which cannot be reconfigured. We extend the model so that each node is assigned a unique identifier from a known identifier space $\mathcal{U}$ of size $N$, and has unrestricted local memory and computational power, as well as access to independent private random bits. Communication is exclusively through the global circuit: In each round, every node either beeps or listens on the global circuit. All listening nodes receive the same binary feedback: $1$ if at least one node beeps and $0$ otherwise. The feedback does not reveal the number or identities of the beeping nodes. Beeping nodes receive no feedback. Communication is synchronous and fault-free. No additional communication through graph edges is permitted. We call this variant the \emph{fixed-global-circuit GRC}. A \emph{randomized leader-election algorithm} is here required to be
Las Vegas: it must guarantee that at most one node is elected and that no two nodes output different leaders, and, with probability~$1$, every node eventually outputs the identifier of the leader. $T_A$ denotes the running time of an algorithm $A$, that is, the number of rounds until all nodes have produced their output.

In the following theorem, we obtain a lower bound on the running time of any leader-election algorithm in the above GRC variant by simulating it in the single-hop radio network model with strong collision detection (SCD) of Ghaffari, Lynch, and Sastry \cite{ghaffari2012leader}.

\begin{theorem}\label{the:rand-lower-bound}
Let $\mathcal{U}$ be an identifier space of size $N=|\mathcal{U}|$, and let $n=2\eta$ with $2\leq n\leq N$. For every $\varepsilon\in(0,1]$ and every randomized leader-election algorithm $A$ in the fixed-global-circuit GRC model, there exists an assignment of $n$ distinct identifiers from $\mathcal{U}$ such that
\[
\Pr[T_A \leq R]\leq 1-\varepsilon,
\]
where
\[
R=
\min\left\{
\frac{1}{2}\log_2\frac{1}{4\varepsilon},
\left\lceil\log_2\frac{N}{n}\right\rceil-2
\right\}.
\]
\end{theorem}

\begin{proof}
We show that any leader-election algorithm in the fixed-global-circuit GRC model can be simulated by a leader-election algorithm in the SCD model \cite{ghaffari2012leader}. The simulation preserves the probability distributions of execution times and election outcomes, thus lower bounds (including probabilistic ones) for the SCD model transfer to the fixed-global-circuit GRC model.

The simulation works as follows. Each GRC node is simulated by an SCD node. Whenever the simulated node beeps, the simulating node transmits a fixed one-bit message. Whenever the simulated node listens, the simulating node listens to the SCD channel and interprets either a successful reception or a collision as a beep. A transmitting node ignores the additional feedback provided by SCD. Since all nodes of $K_n$ have identical local information (disregarding IDs and random bits), which reveals only $n$, this information can be hardcoded into every simulating node (as the bound of Theorem~15 of~\cite{ghaffari2012leader} still holds when $n$ is known to all nodes).

This simulation reproduces exactly the observations available to every node in the GRC model. Moreover, it preserves the identifiers, arbitrary local memory, computational capabilities, and private random choices of the original nodes. As a consequence, the probability distribution of executions, including termination times and election outcomes, is preserved.

The claimed lower bound then follows from Theorem~15 of~\cite{ghaffari2012leader}.
\end{proof}

Let $c,\delta>0$ be constants and $N\geq n^{1+\delta}$. Choosing $\varepsilon=2n^{-c}$ in Theorem~\ref{the:rand-lower-bound} ensures that both terms of $R$ are $\Omega(\log n)$. Therefore, no algorithm in the fixed-global-circuit GRC model guarantees leader election within $o(\log n)$ rounds with probability at least $1-n^{-c}$.

\subsection{Randomized Leader Election on Complete Graphs via Erd\H{o}s--R\'enyi Random Graphs}\label{subsec:erdos-renyi}

We consider the GRC model on the complete graph $K_n$, $n\geq 2$, with $k=1$ pin per edge, where all nodes start in identical states and each node has access to independent private fair coins. Since every node of $K_n$ has degree $n-1$, and GRC state machines may depend on the degree~\cite{DBLP:conf/wdag/EmekGH24}, every node can infer $n$. Accordingly, the state space of a node may grow with $n$. Logarithms are to base~$2$.

For leader election, randomization is necessary on $K_n$: since $\sigma(K_n)=n>1$, Theorem~\ref{thm:grc-impossibility} implies that no deterministic GRC algorithm elects a leader on $K_n$ for every port numbering. Unique IDs remove this impossibility, but even then deterministic leader election needs $\Omega(\frac{1}{k}\log n)$ rounds already on paths with $n=2m$ nodes and IDs of $O(\log n)$ bits (Theorem~\ref{the:deterministic-LE}).
With randomization, the Monte Carlo algorithm of Lemma \ref{lem:global-le} (Section \ref{subsec:basic}) needs no IDs and elects a leader in $\Theta(\log n)$ rounds with high probability, using a global circuit that, once established, is never reconfigured. 
With only such a fixed circuit, even unique IDs from a sufficiently large space do not allow a Las Vegas leader-election algorithm to terminate in $o(\log n)$ rounds with high probability (Theorem~\ref{the:rand-lower-bound}).

We devise two randomized algorithms that elect a unique leader on $K_n$ with probability $1-o(1)$: Algorithm~1 runs in $\lceil\log n\rceil+2$ rounds, while Algorithm~2 runs in only $O(\log\log n)$ rounds. Both sample a random subgraph of $K_n$ in $O(1)$ rounds, using the edge pins as isolated channels, and then use a global circuit to elect the nodes corresponding to the vertices of maximum degree in the sampled graph. In the random graphs drawn by either algorithm, there is only one such vertex with probability $1-o(1)$, and a unique leader is elected with that probability. In both algorithms, the running time is dominated by the time required to communicate the maximum degree between the nodes.

\subsubsection{Edge Sampling}

We write $G(n,p)$ for the Erd\H{o}s--R\'enyi random graph model, that is, the distribution over
graphs on $n$ vertices in which each edge is present independently with probability $p$, and $G\sim G(n,p)$ for a random graph $G$ drawn from it. In a round in which all parts of every node are singletons, that is, every pin forms its own part, the circuit of the pin of an edge $e$ consists of that pin alone, so it acts as a beeping channel between the two endpoints of $e$. Recall that a node receives no feedback on a pin on which it beeps.

\begin{lemma}\label{lem:xor-sampling}
There is a $2$-round GRC algorithm that draws a random graph $G\sim G(n,\frac{1}{2})$ on the nodes of $K_n$ such that, upon termination, every node knows which of its incident edges belong to $G$.
\end{lemma}

\begin{proof}
In rounds $0$ and $1$, all parts of every node are singletons; in round $0$, this holds by definition of the initial state. For each incident edge $e=\{u,v\}$, node $u$ draws a fair bit $c_u(e)$ independently at random. It beeps on the pin of $e$ in round $0$ if $c_u(e)=1$, and otherwise beeps on it in round $1$. Each endpoint learns the bit of the other in the one round in which it stays silent: if $c_u(e)=0$, then $u$ is silent in round $0$ and hears a beep on $e$ in that round if and only if $c_v(e)=1$, whereas if $c_u(e)=1$, then $u$ is silent in round $1$ and hears a beep on $e$ in that round if and only if $c_v(e)=0$. The same holds for $v$ by exchanging 
the roles of the two endpoints.
Thus, both endpoints can compute $c_u(e)\oplus c_v(e)$, and both mark $e$ as included in $G$ if and only if $c_u(e)\oplus c_v(e)=1$. Since $c_u(e)\oplus c_v(e)$ is a fair bit, and the bits of distinct edges are independent, $G\sim G(n,\frac{1}{2})$. Finally, as each edge uses only its own pin, these random experiments are carried out in parallel for all
edges, so two rounds suffice.
\end{proof}

\begin{lemma}\label{lem:or-sampling}
Let $q\in(0,1]$ be an integer power of $\frac{1}{2}$, and let $p=1-(1-q)^2$. There is a $1$-round GRC algorithm that draws a random graph $G\sim G(n,p)$ on the nodes of $K_n$ such that, upon termination, every node knows which of its incident edges belong to $G$.
\end{lemma}

\begin{proof}
In round $0$, all parts of every node are singletons, by definition of the initial state. For each incident edge $e$, node $u$ beeps on the pin of $e$ independently with probability $q$. When $q=2^{-j}$ for an integer $j\geq 0$, this can be realized by flipping $j$ independent fair coins and beeping if and only if all flips come up heads, as $\Pr[u \text{ beeps on } e]=(1/2)^j=2^{-j}=q$. Edge $e$ is included in $G$ if and only if at least one of its endpoints beeps on it. An endpoint that beeps knows that $e$ is included; an endpoint that is silent hears a beep on $e$ if and only if the other endpoint beeps. Thus, both endpoints know whether $e$ is included. With this process, each edge is included independently with probability
$1-(1-q)^2=p$.
\end{proof}

\subsubsection{Maximum Finding}

Suppose every node $u$ holds a number $x(u)$ in binary, using a common encoding of exactly $\ell$ bits (padded with leading zeros if necessary), where $\ell$ is known to all nodes. We write this encoding as $b_0(u)b_1(u)\cdots b_{\ell-1}(u)$, where $b_0(u)$ is the most significant bit. In algorithm $\textsc{MaxFind}(\ell)$, initially every node places all its pins in a single part, forming a global circuit that is retained throughout, and every node is a \emph{candidate}. The candidates compare their numbers bit by bit, from the most significant to the least significant one. Specifically, in round $r=0,1,\ldots,\ell-1$ of the algorithm, each candidate $u$ beeps on the global circuit if $b_r(u)=1$; otherwise (i.e., if $b_r(u)=0$), it listens and stops being a candidate if it hears a beep. Nodes that are no longer candidates remain silent. At the end of round $\ell-1$, each node outputs \emph{yes} if it is still a candidate, and \emph{no} otherwise.

Our algorithms in this section use the following maximum-finding primitive. Similar procedures were used for consensus in~\cite{DBLP:journals/jcb/FeldmannPSD22} and, in~\cite{DBLP:journals/nc/PadalkinSW24}, for computing global maxima via computed identifiers, where counters are needed because the identifiers are produced from the least significant bit. Here, all nodes hold numbers of a common length $\ell$ that is known to them and can read the bits of their own number from the most significant bit, so no counters are needed. We assume that the global circuit is formed at the end of the preceding round (by the composition convention of Section~\ref{sec:model}); thus, when composed, $\textsc{MaxFind}(\ell)$ takes exactly $\ell$ rounds. If it is run on its own, one additional round is needed to set up the global circuit.

\begin{lemma}\label{lem:maxfind}
$\textsc{MaxFind}(\ell)$ runs in $\ell$ rounds, and a node $u$ outputs \emph{yes} if and only if $x(u)$ is the maximum among the numbers held by all nodes.
\end{lemma}

\begin{proof}
The number of rounds is immediate. For $0\leq r\leq\ell-1$, let $C_{r+1}$ be the set of candidates at the end of round $r$, and call $b_0(u)\cdots b_{r}(u)$ the \emph{$(r+1)$-prefix} of $u$. We show by induction on $r$ that the following invariant holds at the end of every round $r$: $C_{r+1}$ consists of the nodes having the maximum $(r+1)$-prefix, where prefixes are compared as binary numbers. For $r=0$, all nodes are candidates at the start of the round. If some node $u$ has
$b_0(u)=1$, then exactly the nodes with this property remain candidates, as they beep, while all other nodes hear a beep; otherwise, all nodes remain candidates. Thus, the invariant holds at the end of round $0$. Assume that it holds at the end of round $r-1$, where $1\leq r\leq\ell-1$, and consider round $r$. A node with the maximum $(r+1)$-prefix also has the maximum $r$-prefix and thus, by the induction hypothesis, belongs to $C_r$. Moreover, the $(r+1)$-prefixes of the nodes in $C_r$ can differ only in bit $b_r$. If some $u\in C_r$ has $b_r(u)=1$, then exactly the nodes in $C_r$ with this property remain candidates, as they beep, while all other nodes in $C_r$ hear a beep. Otherwise, no node beeps and all nodes in $C_r$ remain candidates. In both cases, the invariant holds at the end of round $r$, which completes the induction. In particular, at the end of round $\ell-1$, $C_\ell$ consists of the nodes having the maximum $\ell$-prefix. As this prefix is the entire encoding of $x(u)$, the lemma follows.
\end{proof}

\begin{corollary}\label{cor:maxfind-le}
If the numbers $x(u)$ are pairwise distinct, then $\textsc{MaxFind}(\ell)$ solves leader election in $\ell$ rounds; the unique leader is the node holding the maximum number.
\end{corollary}

\subsubsection{Algorithm 1}

The nodes first sample $G\sim G(n,\frac{1}{2})$ using the algorithm of Lemma~\ref{lem:xor-sampling}. Each node $u$ then sets $x(u)=d_G(u)$, its degree in the sampled graph $G$, which it computes locally by counting its incident edges that belong to $G$ (known to $u$ by the same lemma), and runs $\textsc{MaxFind}(\lceil\log n\rceil)$ as a subroutine (as $x(u)\leq n-1$, $\lceil\log n\rceil$ bits suffice). A node declares itself leader if it outputs \emph{yes} in $\textsc{MaxFind}$, and non-leader
otherwise.

To prove the success guarantee of the algorithm, we make use of the following result on the maximum degree of random graphs in the $G(n,\frac{1}{2})$ model:

\begin{lemma}[Erd\H{o}s and Wilson~{\cite{erdHos1977chromatic}}]\label{lem:erdos-wilson} A random graph $G\sim G(n,\frac{1}{2})$ has a unique vertex of maximum degree with probability $1-o(1)$.
\end{lemma}

\begin{theorem}\label{thm:le-dense}
Algorithm~1 runs in $\lceil\log n\rceil+2$ rounds and elects a unique leader with probability $1-o(1)$.
\end{theorem}

\begin{proof}
The running time consists of the $2$ rounds of the sampling algorithm of Lemma~\ref{lem:xor-sampling} and the $\lceil\log n\rceil$ rounds of the subroutine $\textsc{MaxFind}(\lceil\log n\rceil)$ (Lemma~\ref{lem:maxfind}). By Lemma~\ref{lem:maxfind}, a node $u$ declares itself leader if and only if $x(u)$ is the maximum among the numbers held by all nodes. As $x(u)=d_G(u)$, a unique leader is therefore elected if and only if $G$ has a unique vertex of maximum degree. Since Algorithm~1 samples $G$ from $G(n,\frac{1}{2})$ (Lemma~\ref{lem:xor-sampling}), this holds with probability $1-o(1)$ by the lemma of Erd\H{o}s and Wilson (Lemma~\ref{lem:erdos-wilson}).
\end{proof} 

\subsubsection{Algorithm 2}

Algorithm~2 follows the structure of Algorithm~1, with two changes that reduce the number of rounds. First, the nodes sample a much sparser random graph. Let $j=\lceil\log(n/\log^2 n)\rceil$ and $q=2^{-j}$, so that $\frac{\log^2 n}{2n}<q\leq\frac{\log^2 n}{n}$ for sufficiently large $n$. In a single round, the nodes sample $G\sim G(n,p)$, where $p=1-(1-q)^2$, using the algorithm of Lemma~\ref{lem:or-sampling}. Then, since the maximum degree $\Delta(G)$ of $G$ is $O(\log^2 n)$ with probability $1-o(1)$ (as will be shown in the proof of Theorem~\ref{thm:le-sparse}), each node truncates its degree at $R=2^\ell-1$, where $\ell=\lceil\log(12\log^2 n+1)\rceil$, so that the
resulting values can be encoded by every node with the same number $\ell=O(\log\log n)$ of bits. As we also show there, with probability $1-o(1)$ no degree is actually changed by the truncation. Each node $u$ sets $x(u)=\min\{d_G(u),R\}$, encodes it with exactly $\ell$ bits (padded with leading zeros), and runs $\textsc{MaxFind}(\ell)$. As before, a node declares itself leader if it outputs \emph{yes} in $\textsc{MaxFind}$, and non-leader otherwise.

To prove the success guarantee of the algorithm, we make use of the following generalization of the lemma of Erd\H{o}s and Wilson (Lemma~\ref{lem:erdos-wilson}) to sparser random graphs:

\begin{theorem}[Bollob\'as~\cite{bollobas1982vertices}]\label{thm:bollobas}
Let $p\leq\frac{1}{2}$ be an edge probability that may depend on $n$, and suppose $pn/\log n\to\infty$. Then a random graph $G\sim G(n,p)$ has a unique vertex of maximum degree with probability $1-o(1)$.
\end{theorem}

\begin{theorem}\label{thm:le-sparse}
Algorithm~2 runs in $O(\log\log n)$ rounds and elects a unique leader with probability $1-o(1)$.
\end{theorem}

\begin{proof}
The running time consists of the $1$ round of the sampling algorithm of Lemma~\ref{lem:or-sampling} and the $\ell$ rounds of $\textsc{MaxFind}(\ell)$ (Lemma~\ref{lem:maxfind}), that is,
$1+\ell=O(\log\log n)$ rounds. As in the proof of Theorem~\ref{thm:le-dense}, by Lemma~\ref{lem:maxfind} the nodes that declare themselves leader are exactly those for which $x(u)$ is maximum. It remains to show that the following two properties hold with probability
$1-o(1)$: (i)~$G$ has a unique vertex of maximum degree, and (ii)~the
truncation at $R$ has no effect, that is, $x(u)=d_G(u)$ for all nodes $u$.

For (i), since $p=1-(1-q)^2=q(2-q)$ and $0<q\leq1$, we have $1\leq 2-q<2$, and hence $q\leq p\leq 2q$. By the bounds on $q$ stated in the description of the algorithm, we get $p\leq\frac{2\log^2 n}{n}\leq\frac{1}{2}$ and $pn/\log n\geq\frac{\log n}{2}\to\infty$. Since Algorithm~2 samples $G$ from $G(n,p)$ (Lemma~\ref{lem:or-sampling}), (i) follows from Theorem~\ref{thm:bollobas}.

For (ii), the degree $d_G(u)$ is binomial with parameters $n-1$ and $p$, since each of the $n-1$ possible edges at $u$ is present independently with probability $p$. Its mean satisfies
\[
\mu=(n-1)p\leq np\leq 2\log^2 n.
\]
By the definition of $\ell$, we have $2^\ell\geq 12\log^2 n+1$, so
\[
R=2^\ell-1\geq 12\log^2 n\geq 6\mu.
\]
By the Chernoff bound $\Pr[X\geq(1+\delta)\mu]\leq\bigl(e^\delta/(1+\delta)^{1+\delta}\bigr)^\mu$ for $\mu>0$ and $\delta>0$, applied with $X=d_G(u)$ and $1+\delta=R/\mu\geq 6$, we have 
\[
\Pr[d_G(u)\geq R]\leq\left(\frac{e^{\delta}}{(1+\delta)^{1+\delta}}\right)^{\mu}
\leq\left(\frac{e}{1+\delta}\right)^{(1+\delta)\mu}
=\left(\frac{e\mu}{R}\right)^{R}\leq\left(\frac{e}{6}\right)^{R}\leq 2^{-R},
\]
where the second inequality uses $e^{\delta}\leq e^{1+\delta}$, and the last one uses $e/6<1/2$.
A union bound over all $n$ nodes, together with $R\geq12\log^2 n$, gives
\[
\Pr\left[\Delta(G)\geq R\right]\leq n\,2^{-12\log^2 n}=n^{1-12\log n}=o(1).
\]
Thus, with probability $1-o(1)$, no degree reaches $R$, and $x(u)=d_G(u)$ for all $u$.

By a union bound over the failure events of (i) and (ii), both properties hold with probability $1-o(1)$, in which case exactly one node attains the maximum of $x$ and declares itself leader.
\end{proof}

\begin{remark}
On $K_n$, Algorithm~1 matches the $O(\log n)$ running time of the algorithm of Feldmann et al.~\cite{DBLP:journals/jcb/FeldmannPSD22}, and Algorithm~2 improves it to $O(\log\log n)$. All of these algorithms may err with small probability. The algorithm of Feldmann et al.\ succeeds with high probability, i.e., with probability at least $1-n^{-c}$ for any constant $c$~\cite{DBLP:journals/jcb/FeldmannPSD22}, whereas Algorithms~1 and~2 succeed with probability $1-o(1)$. To the best of our knowledge, amplifying the success probability of an $o(\log n)$-round leader election algorithm to $1-n^{-c}$ remains open.
\end{remark}

\section{Maximum Matching on Forests}
\label{sec:maximum-matching}

We now consider the problem of computing maximum matchings in forests.
Let $F = (V_F, E_F)$ be a forest subgraph of the underlying network graph $G$ in the GRC model.
If $F$ and $G$ are not identical, $F$ is represented by each node storing whether it is contained in $V_F$ and which incident edges are in $E_F$.
We present a deterministic algorithm that computes a maximum matching for $F$ within $O(\log n)$ rounds if the nodes have unique IDs of $O(\log n)$ bits.
In the boundedly uniform model, where no IDs are given, the algorithm can be randomized and achieves the same runtime with high probability.

The algorithm uses $2$ pins per edge and runs a local leader election algorithm as a black box that is deterministic when the nodes have unique IDs of $O(\log n)$ bits and randomized otherwise.
\Cref{lem:local-le} shows how this can be implemented.
The same procedure can elect one endpoint of a chain as its leader:
Both endpoints run the local leader election unchanged while all inner nodes connect the pins $(e, i)$ and $(e', i)$ of their incident edges $e$ and $e'$.

\begin{theorem}
    \label{thm:forest-matching-algo}
    A maximum matching in a forest $F$ can be computed within $O(\log n)$ rounds with high probability in the boundedly uniform GRC model, and deterministically if nodes have unique IDs of $O(\log n)$ bits.
\end{theorem}
We first show how to compute a maximum matching on a chain.
Let $(v_0, \ldots, v_\ell)$ be a chain with $\ell \geq 1$ and $v_0$ marked as its leader.
If no local leaders are given, we compute them using the black box procedure.
Now, we orient the chain in the direction away from $v_0$, as described in \Cref{lem:orientation}.
Using this orientation, we run one iteration of the PASC algorithm with $v_0$ sending the beep.
Each node receives either a $0$ or a $1$.
Nodes that received a $0$ ($1$) mark the edge toward their successor (predecessor) as matched, if the edge exists.

\begin{lemma}
    \label{lem:chain-matching-algo}
    On a chain $(v_0, \ldots, v_\ell)$ with $\ell \geq 1$, a given leader $v_0$, and local leaders for all edges, a maximum matching can be computed deterministically in $O(1)$ rounds.
\end{lemma}
\begin{proof}
    When oriented away from $v_0$, the first iteration of the PASC algorithm lets $v_i$ receive $i \bmod 2$.
    This leads to the edges $\set{v_{2i}, v_{2i + 1}}$ being matched for $0 \leq i \leq \lceil \ell/2 \rceil - 1$.
    $\ell$ is the number of edges in the chain.
    If $\ell$ is even, only $v_\ell$ is not matched and $\set{v_{\ell-2}, v_{\ell-1}}$ is the last matched edge.
    If $\ell$ is odd, all nodes are matched and $\set{v_{\ell-1}, v_\ell}$ is the last matched edge.
    In both cases, the matching is valid and maximum.
    Each step takes constant time.
\end{proof}

We now present a recursive algorithm for computing a maximum matching on an arbitrary forest subgraph $F$ of $G$.
If no local leaders are given, we compute them using the black box algorithm.
In the base case of the recursion, every component of $F$ is a chain.
This is detected by letting nodes with degree $>2$ in $F$ beep on a global circuit and observing that no beep was sent.
In this case, the nodes elect a leader at one endpoint of each chain, using the black box, and run the chain matching algorithm on all chains.
Nodes without a neighbor in $F$ do not mark any edge as matched.

If some component of $F$ is not a chain, the nodes identify these components by letting nodes with degree $>2$ beep on circuits spanning each component; such a circuit is established by connecting all pins on edges in $E_F$ into one part.
In each component that received such a beep, they run the following procedure:
Nodes with degree $2$ in $F$ establish circuits for orienting a chain.
Nodes with degree $> 2$ disconnect all pins and listen for beeps on all edges.
Nodes with degree $1$ also disconnect all pins and send a chain orientation beep toward their neighbor, intending to orient the chain away from themselves.
All nodes that received a beep run the matching algorithm for chains, using the leaf nodes as leaders and the directions established by the orientation beeps.
Nodes with degree $>2$ run the procedure independently for each edge that received a beep, acting as the endpoint of a chain for every edge.
Now, every participating node knows which incident edges were matched.
Next, all nodes disconnect their pins.
Nodes with degree $> 2$ that have more than one matched incident edge choose one matched edge arbitrarily and send beeps on all the other matched edges.
Every node receiving such a beep marks the receiving edge as unmatched (including the nodes that sent the beeps).
Finally, every matched node sends a beep toward all neighbors.
The nodes remove every edge receiving a beep in this step from $F$ and repeat the procedure on the residual graph $F'$.
Only unmatched nodes with degree at least $1$ in $F'$ continue.

\begin{proof}[Proof of \Cref{thm:forest-matching-algo}]
    We show that the above algorithm computes a maximum matching on $F$ within $O(\log n)$ rounds; this is with high probability if the model is boundedly uniform and deterministic if unique $O(\log n)$-bit IDs are given.

    \subparagraph*{Correctness.}
    Consider the following greedy matching algorithm for forests:
    Choose any leaf $u$ and add its incident edge $\set{u, v}$ to the matching.
    Remove $u$ and $v$ from the graph and recurse on the residual graph.
    Terminate when the residual graph has no more edges.
    
    \begin{claim}
        \label{claim:greedy-matching-algo}
        The greedy matching algorithm computes a maximum matching for any forest.
    \end{claim}
    \begin{claimproof}
        Let $F$ be a forest and let $\maxmatch{F}$ denote the size of a maximum matching for $F$.
        $\maxmatch{F} = 0$ if and only if $F$ contains no edges.
        Consider any edge $e = \set{u, v}$ in $F$ where $u$ has degree $1$.
        Let $F' = F - \set{u, v}$ be the residual graph after removing $u$ and $v$ from $F$.
        We show that $\maxmatch{F} = 1 + \maxmatch{F'}$.
        First, if $M'$ is a matching for $F'$, then $M' \cup \set{e}$ is a matching for $F$.
        This shows that $\maxmatch{F} \geq \maxmatch{F'} + 1$.
        Next, let $M$ be any maximum matching for $F$.
        If $e \in M$, then $M' := M \setminus \set{e}$ is a matching of size $|M| - 1$ for $F'$, implying $\maxmatch{F} = |M| = |M'| + 1 \leq \maxmatch{F'} + 1$.
        If $e \notin M$, then $u$ must be unmatched in $M$.
        If $v$ is also unmatched in $M$, we can add $e$ to $M$, contradicting the choice of $M$.
        Thus, $v$ is matched by some edge $e' = \set{v, w} \in M$ with $w \neq u$.
        Then, $M' := M \setminus \set{e'}$ is a matching of size $|M| - 1$ for $F'$ again.
        Hence, in any case, $\maxmatch{F} \leq \maxmatch{F'} + 1$.
        Both inequalities together show that $\maxmatch{F} = \maxmatch{F'} + 1$.
        By induction on $\maxmatch{F}$, since the greedy algorithm adds $1$ leaf edge to the matching and recurses on $F'$, the resulting matching will be maximum.
    \end{claimproof}

    \begin{claim}
        \label{claim:greedy-matching-sequence}
        There is a sequence of leaf choices for the greedy algorithm that produces the same matching as the algorithm described above on $F$.
    \end{claim}
    \begin{claimproof}
        First, consider a chain $(v_0, \ldots, v_\ell)$, where $v_0$ is a leaf and $v_1, \ldots, v_{\ell-1}$ have degree $2$ in $F$.
        The sequence of leaf choices $v_0, v_2, \ldots, v_{2(\lceil \ell/2 \rceil - 1)}$ produces the same matching as the chain procedure from \Cref{lem:chain-matching-algo}.
        After matching $v_{2i}$ with $v_{2i + 1}$, both nodes are removed, and if $2i + 2 < \ell$, $v_{2(i + 1)}$ becomes a leaf.

        Now, consider only the components of $F$ containing at least one node of degree $> 2$.
        Let $\leaves \subseteq V_F$ be the set of all leaves in these components of $F$.
        For a leaf $u \in \leaves$, let $\leafpath{u}$ denote the unique path in $F$ from $u$ to the closest node $w$ with degree $> 2$.
        $w$ exists because $u$'s component is not a chain.
        Two paths $\leafpath{u}$, $\leafpath{u'}$ with $u \neq u'$ share at most their endpoint.
        Let $\pathends \subset V_F$ be the set of all nodes with degree $> 2$ such that there exists a $u \in \leaves$ with $w \in \leafpath{u}$, i.e., the endpoints of the leaf paths.
        For $w \in \pathends$, let $\leaves(w) = \set{u \in \leaves \mid w \in \leafpath{u}}$, and let $F(w)$ be the subgraph of $F$ induced by $\set{w} \cup \bigcup_{u \in \leaves(w)} P(u)$.
        Because in every leaf path $\leafpath{u}$ for $u \in \leaves$, only the endpoint has degree $> 2$, the $F(w)$ are disjoint and the only possible edge between $F(w)$ and $F(w')$ is $\set{w, w'}$.
        In one iteration, our algorithm only adds edges on the paths $\leafpath{u}$ for $u \in \leaves$ to the matching.
        Therefore, we can process the $F(w)$ separately in any order.
        Let $w \in \pathends$ be arbitrary.

        Consider any $u \in \leaves(w)$ such that $\leafpath{u}$ has an even number of edges.
        Then, the chain matching algorithm on $\leafpath{u}$ matches all nodes of the path except $w$.
        We let the greedy algorithm choose the nodes on $\leafpath{u}$ as described above, removing the nodes $\leafpath{u} \setminus \set{w}$ from the graph.

        Now, all remaining paths $\leafpath{u}$ for $u \in \leaves(w)$ have odd length.
        The chain matching algorithm will match $w$ for every path $\leafpath{u}$.
        $w$ selects one of the incident matched edges and sends a beep to all others, excluding these edges from the matching.
        Let $u^\ast \in \leaves(w)$ be the leaf of the path chosen by $w$.
        We choose the nodes in $\leafpath{u^\ast}$ as described above, which removes all nodes in $\leafpath{u^\ast}$ from the graph.
        For all other paths $\leafpath{u} = (u = v_0, v_1, \ldots, v_\ell = w)$ with $u \neq u^\ast$, we choose the nodes $v_0, v_2, \ldots, v_{\ell-3}$, in this order.
        This matches $v_0, \ldots, v_{\ell-2}$ and leaves the singleton node $v_{\ell-1}$; this node is not matched by either algorithm.
        Note that $w$ is matched if and only if at least one path $\leafpath{u}$ with $u \in \leaves(w)$ has odd length.

        After processing all $w \in \pathends$ in this way, all leaf paths $\leafpath{u}$ for $u \in \leaves$ have been matched in the same way as described in our algorithm, so the residual graphs of both algorithms are the same.
        The remaining components are processed recursively in an arbitrary order.
    \end{claimproof}
    By Claims~\ref{claim:greedy-matching-algo} and~\ref{claim:greedy-matching-sequence}, our algorithm computes a maximum matching for $F$.

    \subparagraph*{Runtime.}
    The black box procedure runs once at the start of the algorithm to elect local leaders, and once on every component of $F$ simultaneously in the base case, where all components are chains.
    These steps together take $O(\log n)$ rounds with high probability in the boundedly uniform model, and the same time deterministically with given $O(\log n)$-bit IDs.
    One iteration of the recursive algorithm, where $F$ has nodes with degree $> 2$, takes $O(1)$ rounds, since all leaf paths are processed simultaneously.
    It remains to bound the number of recursive steps until the base case is reached.

    For any graph $F$, let $\branches(F) := \set{v \in V_F \mid d_F(v) \geq 3}$ be the set of \emph{branch nodes}, i.e., nodes with degree $\geq 3$, in $F$.
    Because removing the matched nodes and edges only reduces degrees, we have $\branches(F') \subseteq \branches(F)$, where $F'$ is the residual graph after running one iteration of the recursive algorithm.
    We define the helper graph $\branchg(F) = (\branches(F), E_\branchg)$, where $\set{w, w'} \in E_\branchg \iff w \neq w'$ and there is a path between $w$ and $w'$ in $F$ where all internal nodes have degree $2$.
    $\branchg(F)$ is a forest if $F$ is a forest.
    Observe that for every branch node $w \in \branches(F)$, every incident edge defines a unique path of degree-$2$ nodes leading either to a leaf or to another branch node.
    Therefore, $d_F(w) = |\leaves(w)| + d_{\branchg(F)}(w) \geq 3$.
    To show that the number of branch nodes is reduced significantly, we use the following fact from graph theory:
    \begin{claim}
        \label{claim:num-nodes-deg-d}
        In any forest with $n \geq 2$ nodes, the number of nodes with degree at least $d \geq 2$ is bounded by $\frac{n - 2}{d - 1}$.
    \end{claim}
    \begin{claimproof}
        Let $n_d$ denote the number of nodes with degree $d$, and let $n_{\geq d} := \sum_{d' \geq d} n_{d'}$.
        We have $\sum_{d=0}^{n-1} n_d = n$ and the sum of all degrees is at most $2 (n - 1)$.
        Then $2 (n - 1) \geq \sum_{d'=0}^{n-1} d' \cdot n_{d'} \geq \sum_{d'=0}^{d-1} n_{d'} + d \cdot \sum_{d'=d}^{n-1} n_{d'} = (n - n_{\geq d}) + d \cdot n_{\geq d}$.
        We obtain $2n - 2 \geq n + d \cdot n_{\geq d} - n_{\geq d} \iff n - 2 \geq (d - 1) \cdot n_{\geq d} \iff \frac{n - 2}{d - 1} \geq n_{\geq d}$.
    \end{claimproof}
    In particular, $n_{\geq 3} \leq \frac{n - 2}{2}$.
    Consider any branch node $w \in \branches(F')$.
    $w$ still has degree at least $3$ in $F'$.
    Since all leaf paths $\leafpath{u}$ for $u \in \leaves(w)$ were removed, we have $3 \leq d_{F'}(w) \leq d_F(w) - |\leaves(w)| = d_{\branchg(F)}(w)$.
    Since $\branchg(F)$ is a forest, we have $|\branches(F')| \leq n_{\geq 3}(\branchg(F)) \leq \frac{|\branches(F)| - 2}{2}$.
    Therefore, if $|\branches(F)| \geq 2$, one iteration of the algorithm reduces the number of branch nodes in $F$ at least by half.
    If $|\branches(F)| < 2$, then $F$ either contains only chains and singleton nodes ($\branches(F) = \emptyset$), or all edges incident to the only $w \in \branches(F)$ belong to leaf paths, which will be removed after one iteration.
    Hence, it takes $O(\log n)$ iterations until all components of the residual graph are chains or singletons.
\end{proof}

\section{Conclusion and Open Problems}
\label{sec:conclusion}

We advance the exploration of reconfigurable circuit communication, focusing on several fundamental problems and restricted network topologies, and obtaining both upper and lower bounds.
On oriented chains, exactly the regular languages can be decided within constant time, and any non-regular language requires $\Omega(\log n)$ rounds for infinitely many $n$.
Languages defined by Presburger predicates can be decided in $O(\log n)$ rounds, and majority (which is not regular) can be decided in $\Theta(\log n)$ rounds.
It is left open which other languages can be decided in logarithmic time on oriented chains.
On arbitrary connected graphs, where the input is a multiset rather than an ordered sequence of symbols, Presburger predicates can be decided within $O(\log n)$ rounds with high probability.

Further, we showed that the symmetricity construction of Yamashita and Kameda~\cite{yamashita1996computing} extends to GRC:
If the network graph has symmetricity $s > 1$, deterministic algorithms are doomed to produce $s$-symmetric outputs, even with unbounded memory and knowledge of the network topology.
In particular, deterministic leader election is possible in the topology-informed GRC model if and only if the symmetricity of the network is $1$.
The impossibility also holds for the boundedly uniform model but it remains open whether further graphs become unsolvable in that case.

Using a proof technique based on half-edges, we showed an $\Omega(\frac{1}{k} \log n)$ lower bound for deterministic leader election on chains, even when unique $O(\log n)$-bit IDs are given.
Electing the node with the maximum ID via bitwise comparison on a global circuit is therefore worst-case optimal.
Even with randomization, we showed that reconfiguration is required to break this bound:
If only a fixed global circuit in $K_n$ may be used for communication, no Las Vegas leader election algorithm can succeed with high probability within $o(\log n)$ rounds.
In contrast, we presented a Monte Carlo leader election algorithm for $K_n$ that succeeds with probability $1 - o(1)$ in $O(\log \log n)$ rounds, using reconfiguration.
To our knowledge, this is the first sublogarithmic leader election algorithm for reconfigurable circuits.
We pay for the improved runtime with a slightly weaker success probability and non-constant local space;
it is left open whether it can be improved to $1 - n^{-c}$ for $o(\log n)$-round Monte Carlo algorithms.
Our algorithm samples Erd\H{o}s--R\'enyi random graphs in constant time.
We believe that this technique may be of independent interest since other useful properties of random graphs may be leveraged at a minimal cost.

Finally, we showed how maximum matchings on forests can be computed in $O(\log n)$ rounds, either deterministically if $O(\log n)$-bit IDs are given, or with high probability in the boundedly uniform model.
On oriented chains, a maximum matching can even be computed in constant time, in contrast to models with purely local communication, where typically linear time is needed.
A corresponding lower bound and matching algorithms for other graph classes remain open.

\bibliography{literature}

\end{document}